\documentclass[sigconf, nonacm]{acmart}

\usepackage{textcase}
\makeatletter
\expandafter\def\expandafter\@secfont\expandafter{\@secfont\MakeTextUppercase}
\makeatother

\usepackage{amsmath}
\usepackage{algorithmic}
\usepackage{graphicx}
\usepackage{textcomp}
\usepackage{xcolor}
\usepackage{colortbl}
\usepackage{listings}
\usepackage{xspace}
\usepackage{multirow}
\usepackage{subcaption}
\usepackage{enumitem}
\usepackage{microtype}
\usepackage{balance}
\usepackage{float}
\usepackage{tikz}
\usetikzlibrary{arrows.meta,positioning}
\newcommand{\smartpara}[1]{\noindent\textbf{#1.}}

\newcommand{\code}[1]{\texttt{#1}}
\newcommand{\system}{SNaQL\xspace}

\newcommand{\midlog}{Midlog\xspace}

\newcommand{\datalog}{Datalog\xspace}

\newcommand{\sqlk}[1]{\text{\ttfamily\footnotesize\bfseries{#1}}}  \newcommand{\rel}[1]{\textit{#1}}        \newcommand{\headof}{\;\mbox{:-}\;}     \newcommand{\edb}{\textsc{edb}\xspace}
\newcommand{\idb}{\textsc{idb}\xspace}
\newcommand{\cte}{\textsc{cte}\xspace}
\newcommand{\scc}{\textsc{scc}\xspace}

\newcommand{\rsn}{RSN\xspace}   \newcommand{\isn}{ISN\xspace}   \newcommand{\tsn}{TSN\xspace}   

\lstdefinelanguage{datalog}{
  morekeywords={input,output,decl,number,symbol,unsigned,float,union,local,multi,all,delta,NULL},
  morecomment=[l]{//},
  sensitive=true,
  morestring=[b]"
}
\lstdefinelanguage{sqldialect}{
  morekeywords={WITH,RECURSIVE,RECURRING,SELECT,DISTINCT,FROM,WHERE,AND,OR,NOT,AS,UNION,ALL,EXCEPT,EXISTS,CREATE,VIEW,DROP,IF,TABLE,PRIMARY,KEY,INTEGER,VARCHAR},
  morecomment=[l]{--},
  sensitive=true,
  morestring=[b]'
}
\definecolor{rank1}{RGB}{150,205,150}
\definecolor{rank2}{RGB}{200,230,200}
\definecolor{rank3}{RGB}{232,245,232}
\RequirePackage[normalem]{ulem}
\definecolor{failurebg}{RGB}{252,230,230}
\newcommand{\failurecell}[1]{\cellcolor{failurebg}\dotuline{#1}}
\newcommand{\rankone}[1]{\cellcolor{rank1}\textbf{#1}}
\newcommand{\ranktwo}[1]{\cellcolor{rank2}#1}
\newcommand{\rankthree}[1]{\cellcolor{rank3}#1}
\begin{document}

\title{Efficient Datalog Processing in Recursive SQL}

\author{Amir Shaikhha}
\affiliation{
  \institution{TU Darmstadt, hessian.AI, University of Edinburgh}
  \city{}
  \country{Germany, United Kingdom}
}
\email{amir.shaikhha@tu-darmstadt.de}

\author{Anna Herlihy}
\affiliation{
  \institution{EPFL}
  \city{}
  \country{Switzerland}
}
\email{anna.herlihy@epfl.ch}

\author{Hung Ngo}
\affiliation{
  \institution{RelationalAI}
  \city{}
  \country{United States}
}
\email{hung.ngo@relational.ai}

\begin{abstract}
\datalog's concise, rule-based syntax makes it a natural fit for fixed-point problems such
as graph analytics and static program analysis. SQL also offers fixed-point evaluation,
with less concise syntax but benefiting from decades of advances in query optimization and
execution. Many analyses, however, require more expressive forms of recursion:
points-to analysis, context-free language reachability, and
ontology reasoning rely on \emph{non-linear} recursion, where a recursive relation is joined
with itself or with other relations in the same recursive group, and on {\em mutual} recursion,
where several relations are defined in terms of each other. Most SQL engines reject
mutually recursive queries and evaluate each recursive iteration against a working table
containing only the \textit{delta}, tuples derived in the previous iteration. For non-linear
queries, this delta alone is insufficient: evaluation also requires the \textit{accumulated} relation
that contains every tuple derived so far. Existing \datalog-to-SQL compilers therefore
either support only linear recursion without mutual recursion, restricting the set of
analyses that can be executed, or drive the fixed point from outside the engine, hiding the
full fixed-point computation from the query optimizer.

This paper proposes \system, a compiler that translates \datalog with stratified negation, including non-linear and mutually recursive programs, into a single SQL query on unmodified engines.
\system expands each rule into its semi-naive variants, fuses each mutually recursive group into one relation, and provides three SQL translations that make the accumulated relation available alongside the delta. Across eight workloads covering four non-linear programs, \system on Umbra outperforms the state-of-the-art \datalog engine Souffl\'e on every workload, with geometric mean speedups of
  3.83$\times$ over its default schedule and 2.01$\times$ over its best schedule, with speedups up to 18.35$\times$.
  It beats Umbra's own \datalog frontend on six workloads, and its portable encodings run on Hyper and PostgreSQL.
  \system thus shows that a relational engine can be competitive with dedicated \datalog engines.
  Our evaluation also exposes limitations in SQL engines' recursion support, including incorrect results, engine failures, and poor query plans.
\end{abstract}
\maketitle

\pagestyle{plain}

\section{Introduction}\label{sec:intro}
Datalog is a declarative query language that has gained popularity for fixed-point problems like certain problems in graph analytics and static program analysis.
Analyses such as points-to analysis, context-free language (CFL) reachability, and ontology reasoning can be expressed naturally as small sets of recursive rules.
The programmer writes only the rules and leaves implementation details like worklists and dependency tracking to the engine.
This combination of concision, expressiveness, and performance has made \datalog a popular choice for analysis frameworks in academia and industry~\cite{souffle,flowlog,aref2015design,aref2025rel,bravenboer2009strictly}.

Relational engines independently developed recursion support: the \emph{recursive common table expressions} (\cte{}s) of SQL:1999 expose the entire fixed-point computation to the engine's query optimizer and parallel execution machinery~\cite{sql1999,eisenberg1999sql}.
Compiling \datalog to recursive SQL is therefore an attractive alternative to building specialized runtimes: the generated query runs on unmodified engines and benefits from decades of query-processing engineering and future engine improvements.

The recursion these workloads require, however, differs fundamentally from the recursion SQL provides.
Andersen-style points-to analysis joins the \rel{PointsTo} relation with itself in its load-and-store rules.
CFL reachability concatenates two derived paths, and context-sensitive pointer analysis and ontology reasoning combine such rules with mutual recursion.
All of these programs are \emph{non-linear}: at least one rule references the relation it defines, or relations mutually recursive with it, more than once in the same join.
Linearization, rewriting a non-linear program into an equivalent linear one, applies only to restricted classes of programs~\cite{zhang1990linearize,ramakrishnan1989proof,afrati2003linearizability,gaifman1993undecidable}.

Recursive SQL evaluates the recursive iteration against a \emph{working table} that holds only the tuples produced in the previous iteration, called the \emph{delta} relation.
The standard admits only linear queries~\cite{sql1999}, and several engines that accept non-linear ones silently return incomplete results.
To be complete for non-linear rules, the recursive iteration must also read the \emph{accumulated} relation, which holds all tuples derived so far.
PostgreSQL, DuckDB, Umbra, and most other engines reject mutually-recursive \cte{}s, with MariaDB as an exception~\cite{shalygina2017}.
Existing \datalog-to-SQL systems therefore either restrict recursion to the linear fragment~\cite{dl2sql,herlihy2025static} or implement it outside the engine's recursion mechanism, by fixed-depth unrolling or by a host program that issues one statement per rule and iteration~\cite{SkvortsovXBL24,terracina2008,FanZZAKP19}. Other approaches introduce constructs that lift these restrictions but require changes inside the engine~\cite{hirn2023fix,BambergHG25,MaterializeWMR,gu2019rasql}.

We propose \system (Semi-Naive SQL), a compiler that translates non-linear and mutually recursive \datalog into a single recursive SQL query on unmodified engines.
\system builds on semi-naive evaluation, which rewrites each recursive rule to compute the delta of its head relation.
For a non-linear rule, rewriting produces several \emph{delta rules}: each reads the delta of one recursive body relation and the accumulated state of the others.
Combining their results and removing previously derived tuples yields the new delta.
This compile-time rewriting is standard in \datalog compilers~\cite{balbin1987generalization,souffle,ArntzeniusK20}; the challenge is to execute these delta rules using existing SQL recursion.
Two obstacles remain: (1) the rules need both delta and accumulated relations, while the working table exposes only the delta, and (2) mutually recursive rules update several relations together, while most engines permit only self-recursive \cte{}s.
\system addresses these obstacles by extending \midlog, a rule-based intermediate language whose rules align one-to-one with \cte{}s~\cite{dl2sql}, with \emph{access modes} that distinguish delta from accumulated references.
It (1) translates the access modes into SQL that either carries both relations in the working table or reads the accumulated state through an engine-provided construct, and (2) fuses each mutually recursive group into one self-recursive relation with tagged members~\cite{dl2sql}.

\system provides three SQL translations that exploit progressively stronger assumptions about, or access to, the engine's recursion state to reduce overhead.
The first, \emph{Timestamped Semi-Naive} (\tsn), carries the accumulated set and delta in the working table, distinguished by a mode column and stamped with an iteration number.
It computes each new delta with \sqlk{EXCEPT} and stops when an \sqlk{EXISTS} check finds no new tuples.
Second, \emph{Iteration-Synchronous Semi-Naive} (\isn) drops the iteration number and its bookkeeping.
Third, \emph{Recurring Semi-Naive} (\rsn) goes further by directly accessing the accumulated state: it carries only the delta and avoids copying the accumulated set in every iteration, using Umbra's \sqlk{UNION ALL RECURRING} construct or DuckDB's \sqlk{RECURRING} qualifier.
All three encodings produce a single query over one consistent snapshot, without a driver program, per-iteration client round trips, or explicit table creation.
The query can therefore run on a read-only replica or serve as a view or subquery within a larger SQL query.

Combining mutually recursive relations makes them expressible in SQL, but also adds overhead: tuples carry a tag and any padding needed to align their columns, and every iteration evaluates all rules in the group.
We reduce this overhead with two optimizations.
\emph{Inlining} (O1) substitutes the definitions of eligible relations into the rules that use them, leaving fewer relations in the recursive group.
For the \rsn translation, \emph{bag-to-set} (O2) lets the engine remove previously derived tuples through set recursion instead of an explicit anti-join against the accumulated relation.
A simple heuristic uses the program's recursive structure and the target engine to choose which optimizations to apply.

In summary, our contributions and the organization of the rest of the paper are as follows.
\begin{itemize}[leftmargin=*]
  \item We identify the limitations of recursive SQL that prevent it from directly evaluating common non-linear \datalog analyses, including cases where engines silently return incomplete results (Section~\ref{sec:nonlinear}).
  \item We present \system's compilation scheme: it extends \midlog with delta and accumulated access modes, rewrites recursive rules into delta rules, and fuses mutually recursive groups into single self-recursive relations (Section~\ref{sec:compile}).
  \item We develop three SQL translations, \tsn, \isn, and \rsn, and explain their engine requirements and per-iteration costs (Section~\ref{sec:encodings}).
  We then introduce inlining and bag-to-set optimizations to reduce evaluation overhead (Section~\ref{sec:opt}).
  \item We evaluate \system on DuckDB and Umbra against Souffl\'e, Flowlog, and Umbra's native \datalog frontend across twelve workloads (Section~\ref{sec:exp}).
  On the eight main workloads, at 8 threads, \system on Umbra beats Souffl\'e's default and best schedules by geometric means of 3.83$\times$ and 2.01$\times$, respectively.
  It achieves a geometric mean speedup of 1.31$\times$ over Flowlog, although Flowlog wins three of the four single-relation workloads.
  On four workloads with larger recursive groups, it beats Souffl\'e on only one; we analyze the limitations behind these results.
  We also demonstrate portability to Hyper and, after a syntactic rewrite, PostgreSQL, though with substantial performance costs.
  The evaluation also exposes engine failures and poor query plans in existing SQL engines' support for recursion.
\end{itemize}
 
\section{Background}\label{sec:background} This section reviews the two languages that
\system bridges, \datalog with its fixed-point evaluation and
recursive SQL, and introduces \midlog, the intermediate language
that aligns them.

\subsection{Datalog}\label{sec:bg-datalog}
A \datalog program is a set of rules of the form
$H(\vec{t}) \headof L_1, \ldots, L_n$,
where the \emph{head} $H(\vec{t})$ is an \emph{atom}, a relation name applied to a tuple of terms (variables or constants), whose length is the relation's \emph{arity}, and each \emph{body literal} $L_i$ is a positive atom, a negated atom $\neg R(\vec{t})$, or a comparison $t \mathbin{\theta} t'$ with $\theta \in \{=, \neq, <, \leq, >, \geq\}$.
A \emph{fact} is an atom of constants asserted as a rule with an empty body.
Relations defined only by facts are \emph{extensional} (\edb); those defined by rules with nonempty bodies are \emph{intensional} (\idb).
We use Souffl\'e's syntax~\cite{souffle}: \code{.decl} declares a relation with named, typed columns, \code{.input} loads an \edb from a file, and \code{.output} marks results.

The \emph{predicate dependency graph} has an edge from $R$ to $H$ whenever $R$ appears in a rule body defining $H$.
A \emph{strongly connected component} (\scc) is a maximal set of mutually reachable relations.
An \scc with a cycle forms a \emph{recursive group}, or \emph{group}: its relations are mutually recursive, or self-recursive for a singleton.
A body atom is \emph{recursive} if its relation belongs to the same recursive group as the rule's head.
Bottom-up evaluation computes each \scc's least fixed point before evaluating its dependents~\cite{abiteboul1995foundations}.
We support \emph{stratified negation}: negated body literals refer only to already evaluated relations in earlier \scc{}s.
Our scope excludes aggregates and functors, which the compiler rejects with an error identifying the construct and rule, as well as Souffl\'e extensions such as equivalence relations, subsumption, choice domains, records, and provenance.

\smartpara{Semi-naive evaluation}
\emph{Naive} fixed-point evaluation applies every rule to the full relations in each iteration, rederiving known facts.
\emph{Semi-naive} evaluation reduces this work by tracking, for each recursive relation $R$, the \emph{delta} $\Delta R$ of tuples derived in the previous iteration~\cite{bancilhon1985naive,BancilhonR86}.
New facts must involve at least one new tuple, so a rule with one recursive body atom reads $\Delta R$ instead of $R$.
With $k \geq 2$ recursive body atoms, a common implementation produces $k$ delta rules, each reading the delta at one position and accumulated relations at the others~\cite{balbin1987generalization}.
For example, the non-linear rule
$T(x,z) \headof T(x,y), T(y,z)$
expands into two delta rules:
\[
\Delta T'(x,z) \headof \Delta T(x,y),\, T(y,z)
\qquad
\Delta T'(x,z) \headof T(x,y),\, \Delta T(y,z)
\]
Here, $T$ is the \emph{accumulated} relation containing all tuples derived so far.
Combining their results and removing tuples already in $T$ gives the next delta $\Delta T'$.
\system implements this $k$-way expansion in SQL (Section~\ref{sec:compile}).

\subsection{Recursive SQL}\label{sec:bg-sql}
A common table expression (\cte) is a named query defined within a SQL statement; a recursive \cte can reference itself.
SQL:1999 introduced the following syntax:
\begin{center}
$\sqlk{WITH RECURSIVE}\; R(\vec{c})\; \sqlk{AS}\; (\,Q_{\mathit{base}}\; \sqlk{UNION}\; Q_{\mathit{step}}\,)\; \ldots$
\end{center}
The engine first evaluates the \emph{base-case query} $Q_{\mathit{base}}$ and places its results in a \emph{working table} $W_0$, removing duplicates under \sqlk{UNION}.
It then repeatedly evaluates the recursive query $Q_{\mathit{step}}$, with each reference to $R$ reading the current working table.
With \sqlk{UNION ALL}, the results become the next working table directly: $W_{i+1} = Q_{\mathit{step}}(W_i)$.
With \sqlk{UNION}, the engine also removes duplicates and previously produced rows: $W_{i+1} = Q_{\mathit{step}}(W_i) \setminus \bigcup_{j \leq i} W_j$.
Evaluation ends when the working table is empty, and the query returns the union of the working tables from all iterations.
For \emph{linear} recursion, where each branch of $Q_{\mathit{step}}$ references $R$ at most once, the \sqlk{UNION} form implements semi-naive evaluation: the working table holds the delta, which is sufficient to derive all new tuples.
The standard permits only linear recursion and restricts aggregation and negation to stratified uses~\cite[Subclause~7.12, Syntax Rule~1)g)]{sql1999}.
For non-linear recursion, reading only the working table can miss results (Section~\ref{sec:nonlinear}).
Recently, engines such as DuckDB and Umbra also provide access to the accumulated relation $R_i = \bigcup_{j \leq i} W_j$ during iteration $i+1$, through constructs such as \sqlk{RECURRING}~\cite{hirn2023fix} (Section~\ref{sec:enc-rsn}).

\subsection{The Midlog Intermediate Language}\label{sec:bg-midlog}
\system builds on \midlog, a rule-based intermediate language designed to simplify the translation from \datalog to SQL~\cite{dl2sql}.
\midlog combines all \datalog rules defining the same relation into one rule whose body is a union of \emph{conjunctions}, each corresponding to an original rule body.
The columns produced by each conjunction use the relation's declared column names, so the branches of the union agree on their output schema.
A rule can also contain \emph{local rules}, whose names are visible only within the enclosing rule's scope.
Relations needed outside their \scc are instead defined at the top level, where other groups can reference them.
This structure maps directly to SQL: each \midlog rule becomes a \cte, each conjunction becomes a \sqlk{SELECT} branch, and each local rule becomes a nested \cte.

To produce this representation, the compiler first normalizes the \datalog rules: each has a single head atom, atoms contain only variables, and no variable appears twice in the head.
It then uses Tarjan's algorithm~\cite{tarjan1972depth} to identify \scc{}s and groups their rules for translation together.
Once the rules are in \midlog, generating SQL largely consists of translating each construct into its SQL counterpart.
For the linear fragment, prior work uses recursive \cte{}s to let the engine compute the fixed point~\cite{dl2sql}.
Non-linear rules need additional support because their delta rules also read accumulated relations; Sections~\ref{sec:compile} and~\ref{sec:encodings} explain how \system extends \midlog and its SQL translation to provide it, respectively.
 
\section{Non-linear Datalog}\label{sec:nonlinear}
\system targets \datalog with stratified negation, including non-linear and mutually recursive programs, within the scope described in Section~\ref{sec:bg-datalog}.
This section defines these forms of recursion and shows why common analyses need them.
It then explains the two obstacles to evaluating these programs in recursive SQL: limited access to accumulated relations and limited support for mutual recursion.
Sections~\ref{sec:compile} and~\ref{sec:encodings} show how \system addresses both.

\subsection{Recursive Structure}\label{sec:nl-def}
A \datalog rule is \emph{recursive} if it contains at least one recursive body atom, \emph{linear} if it contains at most one, and \emph{non-linear} if it contains two or more.
A program is non-linear if at least one of its rules is non-linear; \system supports both linear and non-linear programs.
Two structural features influence the size of the generated SQL query.
The first, $S$, is the number of relations in the largest recursive group.
\system combines each group's relations into one self-recursive relation through \emph{fusion} (Section~\ref{sec:compile-fusion}).
The second, the \emph{recursive-join degree} $K$, is the maximum number of recursive body atoms in any rule.
It bounds the number of delta rules produced by expanding a single rule (Section~\ref{sec:compile-sn}); linear programs have $K \leq 1$.
We measure $S$ and $K$ before optimization and use them to select optimizations (Section~\ref{sec:opt}).
Fusion currently requires matching types at shared column positions.

\begin{figure}
\begin{lstlisting}[language=datalog]
.decl Edge(src: number, dest: number)
.input Edge
.decl Path(src: number, dest: number)
.output Path
Path(x, y) :- Edge(x, y).
Path(x, z) :- Path(x, y), Path(y, z).  // non-linear
\end{lstlisting}
\vspace{-0.3cm}
\caption{Transitive closure by squaring, the running example: the recursive rule joins \rel{Path} with itself ($S = 1$, $K = 2$).}
\Description{A six-line Datalog program computing transitive closure with a non-linear recursive rule.}
\label{fig:tc-nl}
\vspace{-0.3cm}
\end{figure}

The eight main benchmark workloads shown in Table~\ref{tab:bench} have $S \leq 3$ and $K \leq 3$; four additional \emph{wide-group} workloads have recursive groups of four to six relations.
Our running example is transitive closure by squaring (Figure~\ref{fig:tc-nl}): its recursive rule joins \rel{Path} with itself, so $S = 1$ and $K = 2$.
Graspan's context-sensitive pointer analysis (Figure~\ref{fig:cspa})~\cite{graspan} has three mutually recursive relations ($S = 3$) and a rule with three recursive body atoms ($K = 3$).

\subsection{Motivating Examples}\label{sec:nl-analyses}
The analyses below form our benchmark suite (Section~\ref{sec:exp}) and naturally combine recursively derived facts to infer new ones.
Compilers limited to linear recursion need an equivalent linear formulation or a simplified analysis.
For example, prior work considered a linear variant of Doop's points-to analysis~\cite{dl2sql}.

\smartpara{Points-to analysis} Andersen's analysis (\code{andersen})~\cite{andersen1994program} derives \rel{PointsTo} facts from address-of, copy, load, and store constraints.
Its load rule, $\rel{PointsTo}(y,w) \headof\allowbreak \rel{Load}(y,x),\allowbreak \rel{PointsTo}(x,z),\allowbreak \rel{PointsTo}(z,w)$, follows two links: from the pointer $x$ to an object $z$, then from $z$ to the object $w$ whose address it stores.
Both links come from \rel{PointsTo}, so the load rule joins it with itself, as does the store rule.
Doop-style Java points-to analysis~\cite{bravenboer2009strictly} uses a similar pattern for fields: deriving \rel{InstanceFieldPointsTo} requires \rel{VarPointsTo} facts for both the base object and the stored value.
Our Doop benchmarks have mutually recursive groups of four to six relations (Section~\ref{sec:exp-limits}).

\begin{figure}
\begin{lstlisting}[language=datalog]
ValueFlow(y, x)   :- Assign(y, x).
ValueFlow(x, y)   :- Assign(x, z), MemoryAlias(z, y).
ValueFlow(x, y)   :- ValueFlow(x, z), ValueFlow(z, y).
MemoryAlias(x, w) :- Dereference(y, x), ValueAlias(y, z),
                       Dereference(z, w).
ValueAlias(x, y)  :- ValueFlow(z, x), ValueFlow(z, y).
ValueAlias(x, y)  :- ValueFlow(z, x), MemoryAlias(z, w),
                       ValueFlow(w, y).
ValueFlow(x, x)   :- Assign(x, y).
ValueFlow(x, x)   :- Assign(y, x).
MemoryAlias(x, x) :- Assign(y, x).
MemoryAlias(x, x) :- Assign(x, y).
\end{lstlisting}
\vspace{-0.3cm}
\caption{Context-sensitive pointer analysis (\code{cspa})~\cite{graspan}: one \scc of three mutually-recursive relations ($S = 3$), whose second \rel{ValueAlias} rule has three recursive body atoms ($K = 3$).}
\Description{The ten Datalog rules of the cspa analysis over Assign and Dereference inputs.}
\label{fig:cspa}
\vspace{-0.4cm}
\end{figure}

\smartpara{CFL reachability} Context-free language (CFL) reachability finds paths whose edge labels form a word in a context-free language.
Dyck reachability (\code{dyck}) uses balanced brackets and underlies many alias and data-dependence analyses~\cite{reps1998program}.
Our benchmark uses the grammar $D \rightarrow 00 \mid 11 \mid 0D0 \mid 1D1 \mid DD$, where each label serves as its own closing bracket.
The production $D \rightarrow DD$ joins two derived balanced paths, giving a non-linear \datalog rule.

\smartpara{Alias analysis} The \code{cspa} program in Figure~\ref{fig:cspa} derives value flow, memory aliasing, and value aliasing from assignments and dereferences~\cite{graspan}.
One rule joins two derived value flows, and all three relations are mutually recursive.

\smartpara{Ontology reasoning} The GALEN benchmark (\code{galen}) applies inference rules to a medical ontology until no new facts emerge~\cite{FanZZAKP19}.
For example, $\rel{OutQ}(x,e,o) \headof\allowbreak \rel{OutQ}(x,y,z),\allowbreak R(y,u,e),\allowbreak \rel{OutQ}(z,u,o)$ combines two derived role assertions through a join of \rel{OutQ} with itself.
Five of its six recursive rules contain two recursive body atoms from the group $\{\rel{OutP}, \rel{OutQ}\}$.

\subsection{The Gap between Recursive SQL and Non-linear Datalog}\label{sec:nl-gap}
Two restrictions prevent a direct translation of these motivating examples into the recursive \cte{}s described in Section~\ref{sec:bg-sql}.

\smartpara{The working table only holds the delta}
Suppose we translate the recursive rule in Figure~\ref{fig:tc-nl} by referencing \rel{Path} twice in the recursive query.
Under the working-table semantics, both references read only the delta.
On the chain $a \rightarrow b \rightarrow c \rightarrow d$, the base-case query fills the working table with edges, and the first recursive iteration derives the length-2 paths $(a,c)$ and $(b,d)$.
The next iteration joins only these two new tuples.
They cannot be concatenated, so it produces no rows and evaluation stops.
The length-3 path $(a,d)$ is missed: deriving it requires joining a new length-2 path with an edge that is no longer in the working table.
To derive all paths, the recursive query must also read the accumulated relation.
DuckDB, Hyper, MonetDB, and ClickHouse accept this direct translation but silently return an incomplete transitive closure (see Sections~\ref{sec:enc-requirements}, \ref{sec:exp-setup}, and~\ref{sec:exp-portable} for the tested engine versions).
PostgreSQL instead rejects the query because it contains multiple recursive references.

\smartpara{Limited support for mutual recursion}
Most engines allow a recursive \cte to reference itself but not to participate in a cycle of references with other \cte{}s.
Umbra, DuckDB, and PostgreSQL therefore reject mutually recursive definitions.
MariaDB accepts a restrictive subset of such queries~\cite{shalygina2017}, but rejects our SQL translations for other reasons discussed in Section~\ref{sec:enc-requirements}.
For some linear programs, prior work avoids mutual recursion by choosing one relation as the recursive \cte and defining the other group members as non-recursive \cte{}s nested inside it~\cite{dl2sql}.
\system handles mutual recursion more generally by fusing each group into one self-recursive relation (see Section~\ref{sec:compile-fusion}).

\section{Compiling Non-linear Datalog}\label{sec:compile}
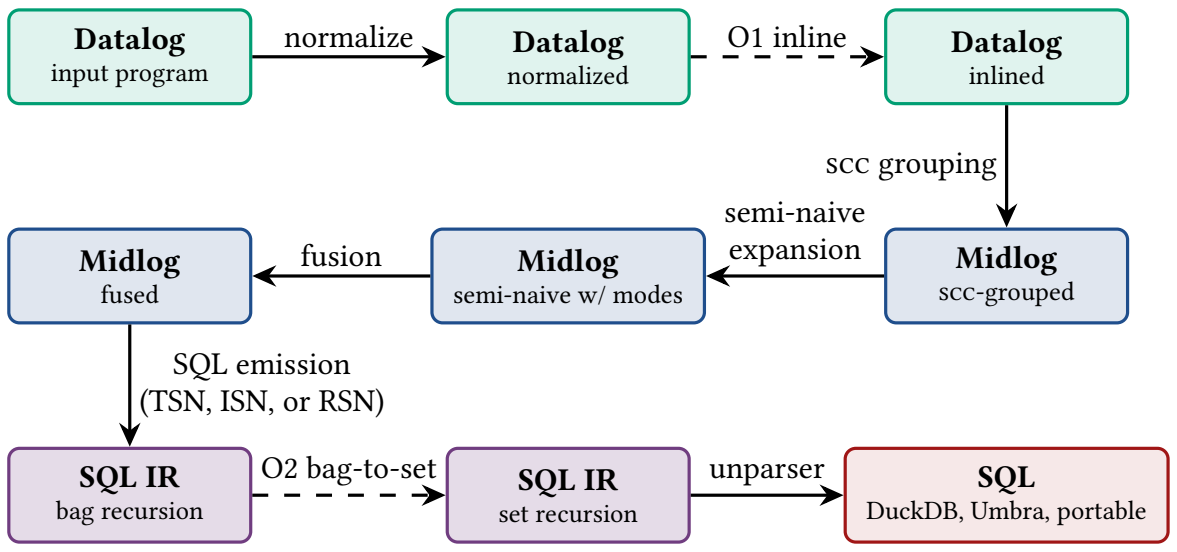
\begin{figure}
\centering
\definecolor{dlcol}{HTML}{009E73}   \definecolor{mlcol}{HTML}{1F4E8C}   \definecolor{ircol}{HTML}{703D80}   \definecolor{sqlcol}{HTML}{A01616}  \begin{tikzpicture}[
  prog/.style={draw, rounded corners=2pt, align=center, inner xsep=4pt, inner ysep=2.5pt,
               minimum height=0.62cm, minimum width=1.6cm, line width=0.6pt, font=\scriptsize},
  dl/.style={prog, draw=dlcol, fill=dlcol!12},
  ml/.style={prog, draw=mlcol, fill=mlcol!14},
  ir/.style={prog, draw=ircol, fill=ircol!18},
  sq/.style={prog, draw=sqlcol, fill=sqlcol!10},
  pass/.style={-{Stealth[length=4.5pt,width=4pt]}, line width=0.6pt},
  opt/.style={pass, dashed},
  lbl/.style={font=\scriptsize, align=center, inner sep=1.5pt},
]
\node[dl] (dl1) at (0,0)   {\textbf{\datalog}\\[-1pt]\tiny input program};
  \node[dl] (dl2) at (2.9,0) {\textbf{\datalog}\\[-1pt]\tiny normalized};
  \node[dl] (dl3) at (5.8,0) {\textbf{\datalog}\\[-1pt]\tiny inlined};
\node[ml] (ml1) at (5.8,-1.45) {\textbf{\midlog}\\[-1pt]\tiny \scc-grouped};
  \node[ml] (ml2) at (2.9,-1.45) {\textbf{\midlog}\\[-1pt]\tiny semi-naive w/ modes};
  \node[ml] (ml3) at (0,-1.45)   {\textbf{\midlog}\\[-1pt]\tiny fused};
\node[ir] (ir1) at (0,-2.9)   {\textbf{SQL IR}\\[-1pt]\tiny bag recursion};
  \node[ir] (ir2) at (2.9,-2.9) {\textbf{SQL IR}\\[-1pt]\tiny set recursion};
  \node[sq] (sql) at (5.8,-2.9) {\textbf{SQL}\\[-1pt]\tiny DuckDB, Umbra, portable};
\draw[pass] (dl1) -- node[lbl, above] {normalize} (dl2);
  \draw[opt]  (dl2) -- node[lbl, above] {O1 inline} (dl3);
  \draw[pass] (dl3) -- node[lbl, left]  {\scc\ grouping} (ml1);
  \draw[pass] (ml1) -- node[lbl, above] {semi-naive\\expansion} (ml2);
  \draw[pass] (ml2) -- node[lbl, above] {fusion} (ml3);
  \draw[pass] (ml3) -- node[lbl, right] {SQL emission\\(\tsn, \isn, or \rsn)} (ir1);
  \draw[opt]  (ir1) -- node[lbl, above] {O2 bag-to-set} (ir2);
  \draw[pass] (ir2) -- node[lbl, above] {unparser} (sql);
\end{tikzpicture}
 \vspace{-0.2cm}
\caption{The \system pipeline: boxes are programs, colored by language, and arrows are passes; the dashed passes, O1 and O2 (Section~\ref{sec:opt}), are optional.}
\Description{A flow diagram from Datalog through normalization, optimizations, Midlog, semi-naive expansion, fusion, and SQL emission to SQL text.}
\label{fig:pipeline}
\vspace{-0.3cm}
\end{figure}

This section explains how \system compiles semi-naive evaluation into \midlog (Figure~\ref{fig:pipeline}).
After normalization and \scc grouping (Section~\ref{sec:bg-midlog}), semi-naive expansion produces delta rules with access modes distinguishing delta from accumulated references (Sections~\ref{sec:compile-modes} and~\ref{sec:compile-sn}).
Fusion then combines each mutually recursive group into one self-recursive relation (Section~\ref{sec:compile-fusion}).
Single-relation groups with only linear rules bypass these transformations (Section~\ref{sec:compile-linear}).
Section~\ref{sec:encodings} describes the SQL translations of the resulting \midlog, and Section~\ref{sec:opt} presents the optional optimizations O1 (inlining) and O2 (bag-to-set).

\subsection{Access Modes}\label{sec:compile-modes}
Semi-naive evaluation needs both the delta from the previous iteration and the accumulated relation containing all tuples derived so far (Section~\ref{sec:bg-datalog}).
\system distinguishes these reads in \midlog by attaching an \emph{access mode} to each recursive body atom: $[\mathit{delta}]$ selects the delta, and $[\mathit{all}]$ selects the accumulated relation.
We call atoms with an access mode \emph{moded atoms}.
Body atoms referring to an \edb or an \idb from an earlier \scc need no mode because those relations remain fixed during the current group's evaluation.

The semi-naive expansion pass assigns a mode to every recursive body atom.
The SQL translations in Section~\ref{sec:encodings} use this mode to map each recursive body atom to a view of either the delta or the accumulated relation.
The rest of the conjunction can then be translated like an ordinary non-recursive query.

\subsection{Semi-Naive Expansion}\label{sec:compile-sn}
\system implements the semi-naive rewriting of Section~\ref{sec:bg-datalog} directly in \midlog.
For each conjunction with $k \geq 1$ recursive body atoms, the expansion pass produces $k$ delta rules, represented as conjunctions with the same head.
The $j$-th delta rule reads the delta at the $j$-th recursive body atom, marked $[\mathit{delta}]$, and the accumulated relations at the others, marked $[\mathit{all}]$.
Conjunctions without recursive body atoms supply the base case and remain unchanged.
In our running example (Figure~\ref{fig:tc-nl}), the base-case rule is preserved and the recursive rule becomes two delta rules:
\begin{lstlisting}[language=datalog]
Path(src, dest) :- Edge(src, dest).
Path(src, dest) :- Path(src, y)[delta], Path(y, dest)[all].
Path(src, dest) :- Path(src, y)[all],  Path(y, dest)[delta].
\end{lstlisting}
With only one recursive body atom ($k = 1$), the rule simply reads that relation's delta.
The same expansion handles mutual recursion: each atom referring to a relation in the head's recursive group takes a turn reading the delta.
For example, the second \rel{ValueAlias} rule in Figure~\ref{fig:cspa} contains three such atoms and produces three delta rules.
For a recursive program, expansion increases the number of conjunctions by at most a factor of $K$, the maximum number of recursive body atoms in any rule.

\subsection{Mutually-Recursive SCC Fusion}\label{sec:compile-fusion}
For the sake of clarity, we assume all data columns have the same type; heterogeneous types can use DLSQL's approach~\cite{dl2sql}.
Semi-naive expansion leaves mutual recursion intact.
To support engines that reject mutually recursive \cte{}s (Section~\ref{sec:nl-gap}), \system \emph{fuses} each group $C = \{H_1, \ldots, H_n\}$ into one self-recursive relation
$R_C(\mathit{tag}, c_0, \ldots, c_{m-1})$,
where $m$ is the largest arity among the group's \emph{members}.
The data columns hold the tuples; the \emph{tag} identifies their member.
Distinct integer tags $T_i$ are assigned deterministically in relation-name order.
DLSQL uses a similar tagged relation for linear programs when no member can serve as the group's primary recursive relation~\cite{dl2sql}.
\system fuses all multi-member recursive groups, preserving delta and accumulated access to their members.

For each member $H_i$, fusion creates two local rules: $\mathit{All}\_H_i$ reads its accumulated tuples, and $\mathit{Delta}\_H_i$ reads its delta.
Both select rows with tag $T_i$ from $R_C$ and return the member's data columns $\vec{c}_i$.
These \emph{moded locals} read $R_C$ with fixed access modes:
\[
\begin{array}{l}
\text{\texttt{local}}\; \mathit{All}\_H_i(\vec{c}_i) \headof R_C(T_i, \vec{c}_i)\,[\mathit{all}].\\
\text{\texttt{local}}\; \mathit{Delta}\_H_i(\vec{c}_i) \headof R_C(T_i, \vec{c}_i)\,[\mathit{delta}].
\end{array}
\]
The body of $R_C$ unions all members' base-case and delta rules, with one \emph{branch} per rule.
For each rule defining $H_i$, fusion adds $\mathit{tag} = T_i$ and maps its output columns, in order, to the shared columns of $R_C$.
Unused columns are padded with $-1$ for numeric types and NULL otherwise.
Each moded body atom $H_j(\vec{s})[\mathit{m}]$ becomes a reference to $\mathit{All}\_H_j(\vec{s})$ or $\mathit{Delta}\_H_j(\vec{s})$, depending on its mode.
All recursive references thus pass through the local rules to $R_C$.
Members must have matching types at shared column positions, as in our evaluation's all-numeric programs.

After fusion, each SQL translation supplies the delta and accumulated relations through the moded locals.
To expose a member as an output or to another group, the compiler adds a top-level rule selecting its tagged rows from the completed fused relation and returning its data columns.

\smartpara{Example} In \code{cspa} (Figure~\ref{fig:cspa}), fusion combines \rel{MemoryAlias}, \rel{ValueAlias}, and \rel{ValueFlow} into one relation with a tag and two data columns.
Figure~\ref{fig:cspamidlog} shows part of the result, using $\mathit{MA}$, $\mathit{VA}$, and $\mathit{VF}$ for the tags $0$, $1$, and $2$, respectively.

\begin{figure}
\begin{lstlisting}[language=datalog,basicstyle=\ttfamily\footnotesize]
MA_VA_VF(tag, c0, c1) :-
  local All_ValueFlow(x,y)   :- MA_VA_VF(VF,x,y)[all].
  local Delta_ValueFlow(x,y) :- MA_VA_VF(VF,x,y)[delta].
  // ... All/Delta locals for MemoryAlias, ValueAlias
  Assign(c0, c1), tag = VF                      union
  Delta_ValueFlow(c0,z), All_ValueFlow(z,c1),
    tag = VF                                    union
  All_ValueFlow(c0,z), Delta_ValueFlow(z,c1),
    tag = VF                                    union
  Delta_ValueFlow(z,c0), All_MemoryAlias(z,w),
    All_ValueFlow(w,c1), tag = VA               union
  // ... remaining delta rules and base cases
ValueFlow(x, y) :- MA_VA_VF(VF, x, y).
\end{lstlisting}
\caption{The \midlog representation of \texttt{cspa} after fusion.}
\label{fig:cspamidlog}
\end{figure}

The \rel{ValueAlias} rule with three recursive body atoms produces three delta rules, one of which is shown.
The final rule recovers the \rel{ValueFlow} output by selecting tuples with tag $\mathit{VF}$.

\smartpara{Negation and comparisons} Stratified negation refers only to input relations or relations computed by earlier groups.
These relations remain fixed while the current group is evaluated, so negated body literals need no access mode.
The compiler translates each negated atom into a correlated \sqlk{NOT EXISTS} subquery and each comparison into a \sqlk{WHERE} condition, ordering the \cte{}s so that dependencies are evaluated first.

\subsection{The Linear Special Case}\label{sec:compile-linear}
A recursive group is linear if each conjunction contains at most one recursive body atom.
When the group has only one relation, \system can use SQL's recursive evaluation directly: the working table already provides the delta that each recursive branch needs.
The compiler omits access modes and emits a \sqlk{WITH RECURSIVE} query that combines the base-case and recursive queries with \sqlk{UNION}.
The engine removes previously derived tuples, so no explicit subtraction is needed.
Linear groups with multiple relations still require fusion to express mutual recursion, but each recursive branch reads only one body atom in delta mode~\cite{dl2sql}.

\section{SQL Translations}\label{sec:encodings}
Expansion and fusion leave us with self-recursive relations whose delta rules read through moded locals.
To translate them into SQL, we must supply both the delta and the accumulated relation, although the working table normally holds only the delta.
We present three SQL translations that exploit progressively stronger assumptions about, or access to, the engine's recursion state to reduce overhead.
\tsn carries both relations in the working table, distinguished by a mode column and stamped with an iteration number (Section~\ref{sec:enc-tsn}).
\isn removes the iteration number when the working table contains only the previous iteration's rows (Section~\ref{sec:enc-isn}).
\rsn avoids carrying the accumulated relation by reading it directly from the engine (Section~\ref{sec:enc-rsn}).
All three translate conjunctions into \sqlk{SELECT} branches in the same way; they differ in how they supply the two views and manage the recursive iteration.
Sections~\ref{sec:enc-requirements} and~\ref{sec:enc-cost} detail their engine requirements and per-iteration costs.

\subsection{Timestamped Semi-Naive (\tsn)}\label{sec:enc-tsn}
The \tsn translation carries both the accumulated relation and the delta inside a recursive \cte.
For a fused relation $R(\vec{c})$, it generates $R\_SN(\mathit{iter}, \mathit{snmode}, \vec{c})$ using \sqlk{UNION ALL}.
The column $\mathit{iter}$ records when a row was emitted; $\mathit{snmode}$ identifies the accumulated relation ($0$) or the delta ($1$).
Since the delta is part of the accumulated relation, each delta tuple appears in both modes, allowing each view to be recovered with a mode filter.
Figure~\ref{fig:tsn-sql} shows the translation of our running example.
At iteration 0, the base-case query emits each tuple once per mode.
Each recursive iteration sets $k$ to one more than the largest stored iteration number and recovers the two views by filtering on mode and $\mathit{iter} = k-1$.
It evaluates the delta rules, combines their results, and uses \sqlk{EXCEPT} to remove tuples already in the accumulated relation.
If this new delta is nonempty, the query emits both the updated accumulated relation and the new delta, stamped with $k$.
An \sqlk{EXISTS} guard prevents the accumulated relation from being re-emitted when the delta is empty, allowing recursion to stop.
The final query selects mode $0$, drops the bookkeeping columns, and uses \sqlk{DISTINCT} to remove repetitions across iterations.

\begin{figure}
\begin{lstlisting}[language=sqldialect,basicstyle=\ttfamily\footnotesize]
WITH RECURSIVE Path_SN(iter, snmode, src, dest) AS (
 ( SELECT 0 AS iter, 0 AS snmode, t1.src, t1.dest FROM Edge AS t1 )
 UNION ALL
 ( SELECT 0 AS iter, 1 AS snmode, t1.src, t1.dest FROM Edge AS t1 )
 UNION ALL (
  WITH _iter(k) AS ( SELECT max(iter) + 1 FROM Path_SN ),
   All_Path(src,dest)   AS ( SELECT src, dest
     FROM Path_SN, _iter WHERE snmode = 0 AND iter = k-1 ),
   Delta_Path(src,dest) AS ( SELECT src, dest
     FROM Path_SN, _iter WHERE snmode = 1 AND iter = k-1 ),
   _DeltaNew(src,dest) AS (
    ( ( SELECT t2.src, t3.dest FROM Delta_Path AS t2,
        All_Path AS t3 WHERE t2.dest = t3.src )
      UNION
      ( SELECT t4.src, t5.dest FROM All_Path AS t4,
        Delta_Path AS t5 WHERE t4.dest = t5.src ) )
    EXCEPT ( SELECT * FROM All_Path ) ),
   _AllNew(src,dest) AS ( ( SELECT * FROM All_Path )
    UNION ( SELECT * FROM _DeltaNew ) )
  ( SELECT k AS iter, 0 AS snmode, src, dest FROM _AllNew, _iter
    WHERE EXISTS ( SELECT * FROM _DeltaNew ) )
  UNION ALL
  ( SELECT k AS iter, 1 AS snmode, src, dest FROM _DeltaNew, _iter )
) ), Path(src, dest) AS (
 SELECT DISTINCT src, dest FROM Path_SN WHERE snmode = 0
) SELECT * FROM Path
\end{lstlisting}
\vspace{-0.3cm}
\caption{\tsn{} SQL translation of the running example (Figure~\ref{fig:tc-nl}), with column aliases elided.
The working table carries the iteration number $\mathit{iter}$ and the mode $\mathit{snmode}$.
For a fused relation, the compiler subtracts a separate view of the whole accumulated relation; for a single relation this view equals \code{All\_Path} (used here).
The \isn SQL translation produces the same query without the $\mathit{iter}$ column, the \code{\_iter} local, and the $\mathit{iter} = k-1$ filters.
}
\Description{A single recursive SQL query implementing semi-naive evaluation with an iteration column, a mode column, EXCEPT-based delta, and an EXISTS termination guard.}
\label{fig:tsn-sql}
\vspace{-0.3cm}
\end{figure}

\subsection{Iteration-Synchronous Semi-Naive (\isn)}\label{sec:enc-isn}
On the engines in Table~\ref{tab:encodings}, each \sqlk{UNION ALL} iteration reads exactly the rows emitted by the previous iteration.
These rows already contain the latest accumulated relation and delta, so the mode column alone distinguishes the two views.
\isn therefore simplifies \tsn by removing the iteration number: the working table becomes $R\_SN(\mathit{snmode}, \vec{c})$, and each view filters only on mode (Figure~\ref{fig:tsn-sql}).
This technique is inspired by temporal elimination~\cite{DBLP:journals/pacmmod/ShaikhhaSSN24} and removes one column, the aggregate that computes the iteration number, and the iteration filter on each read.
If the engine also exposed older rows, \isn would still compute the correct result, but its delta view would include older tuples and repeat work.
If all earlier rows remained visible, that view would contain the entire accumulated relation, reducing the evaluation to naive iteration.
\tsn avoids this extra work by filtering on the latest iteration number.

\subsection{Recurring Semi-Naive (\rsn)}\label{sec:enc-rsn}
Some engines expose the accumulated relation directly, following the \sqlk{RECURRING} table introduced by Hirn and Grust~\cite{hirn2023fix}.
Umbra offers \sqlk{UNION ALL RECURRING}, with \sqlk{RECURRING} referring to the accumulated table inside the recursive query.
DuckDB provides the \sqlk{RECURRING} qualifier, introduced with \sqlk{USING KEY}~\cite{BambergHG25} and documented for \sqlk{UNION ALL} recursion~\cite{duckdbWith}; starting version 1.5.6 also accepts it with \sqlk{UNION}.
At iteration $k$, both constructs expose all rows produced before that iteration, including the current delta.
\rsn uses this access to avoid copying the accumulated relation into each working table.
The working table holds only the delta, so the mode column, \sqlk{EXISTS} guard, and final \sqlk{DISTINCT} are unnecessary.

The \rsn translation creates one recursive \cte per fused relation.
Its base-case query combines the base-case rules, while an inner \sqlk{WITH} defines the moded locals used during each recursive iteration: $[\mathit{all}]$ reads the accumulated table, and $[\mathit{delta}]$ reads the working table.
Figure~\ref{fig:rsn-sql} shows our running example using Umbra's SQL syntax.
The two delta rules from Section~\ref{sec:compile-sn} become two \sqlk{SELECT} queries joined by \sqlk{UNION}: one joins \code{Delta\_Path} with \code{All\_Path}, and the other reverses their roles.
The final \sqlk{EXCEPT SELECT * FROM RECURRING} removes known tuples, leaving the delta for the next iteration.
For DuckDB, the translation uses plain \sqlk{UNION ALL} and reads the accumulated relation as \sqlk{RECURRING.Path}.
A \sqlk{USING KEY} recursion keyed on the whole tuple prevents duplicate tuples in the accumulated relation, but still needs this subtraction to terminate.
For a fused group, each moded local selects its member's tagged rows, and each delta rule produces a branch with that member's tag.

\begin{figure}
\begin{lstlisting}[language=sqldialect,basicstyle=\ttfamily\footnotesize]
WITH RECURSIVE Path(src, dest) AS (
 ( SELECT t1.src, t1.dest FROM Edge AS t1 )
 UNION ALL RECURRING (
  WITH All_Path(src, dest)   AS ( SELECT * FROM RECURRING ),
       Delta_Path(src, dest) AS ( SELECT * FROM Path )
  ( SELECT t2.src, t3.dest FROM Delta_Path AS t2,
    All_Path AS t3 WHERE t2.dest = t3.src )
  UNION
  ( SELECT t4.src, t5.dest FROM All_Path AS t4,
    Delta_Path AS t5 WHERE t4.dest = t5.src )
  EXCEPT SELECT * FROM RECURRING )
) SELECT * FROM Path
\end{lstlisting}
\vspace{-0.3cm}
\caption{\rsn{} translation of the running example in Umbra's SQL syntax, with column aliases omitted. Inside the recursive query, \sqlk{RECURRING} reads the accumulated table and \code{Path} reads the working table containing the delta.}
\Description{A recursive SQL query in Umbra syntax with UNION ALL RECURRING, moded inner CTEs, and an EXCEPT over the recurring table.}
\label{fig:rsn-sql}
\vspace{-0.3cm}
\end{figure}

\subsection{Engine Requirements}\label{sec:enc-requirements}
Table~\ref{tab:encodings} summarizes the engine support needed by each SQL translation.
Except for \rsn's access to accumulated state, the translations use standard SQL constructs, including recursive \cte{}s, \sqlk{UNION}/\sqlk{UNION ALL}, \sqlk{EXCEPT}, and \sqlk{EXISTS} subqueries.
Their arrangement, however, goes beyond SQL:1999: all three define the moded locals in a \sqlk{WITH} clause inside the parenthesized recursive query.
The standard allows \sqlk{WITH} at the start of a query expression, but not inside a parenthesized operand of \sqlk{UNION}.
The four engines in Table~\ref{tab:encodings} accept this placement.

\begin{table}
\caption{The three SQL translations: working-table contents, logical cardinalities, and requirements beyond SQL:1999. $A$ is the accumulated set and $\Delta$ the delta. Input cardinalities are per body atom, before mode or member-tag filtering, not physical reads. Per-iteration output counts exclude the terminating empty iteration; total counts precede final projection and duplicate removal. These are emitted rows, not memory usage. \rsn uses \sqlk{EXCEPT} only without O2.}
\label{tab:encodings}
\vspace{-0.3cm}
\footnotesize
\setlength{\tabcolsep}{3pt}
\begin{tabular}{l|ll|l}
\hline
 & \tsn & \isn & \rsn \\
\hline
Working table & $\mathit{iter}$, mode, $A$, $\Delta$ & mode, $A$, $\Delta$ & $\Delta$ \\
Rows emitted per iteration & \multicolumn{2}{l|}{$|A| + |\Delta|$} & $|\Delta|$ \\
Input cardinality ($[\mathit{all}]$) & \multicolumn{2}{l|}{$|A| + |\Delta|$} & $|A|$ \\
Input cardinality ($[\mathit{delta}]$) & \multicolumn{2}{l|}{$|A| + |\Delta|$} & $|\Delta|$ \\
Total recursive output rows & \multicolumn{2}{l|}{$\sum_k (|A_k| + |\Delta_k|)$} & $|A|$ \\
\hline
Inner \sqlk{WITH} in iteration & yes & yes & yes \\
Several self-references & yes & yes & fused groups \\
Aggregate in iteration & yes & no & no \\
\sqlk{EXCEPT}/\sqlk{EXISTS} in iteration & yes & yes & \sqlk{EXCEPT} \\
Accumulated table & no & no & yes \\
\hline
Evaluated on & \multicolumn{2}{l|}{\begin{tabular}[t]{@{}l@{}}DuckDB, Umbra, Hyper,\\ PostgreSQL$^\dagger$\end{tabular}} & {\begin{tabular}[t]{@{}l@{}}DuckDB, \\ Umbra\end{tabular}} \\
\hline
\end{tabular}
\\[2pt]{\footnotesize $^\dagger$after the single-reference rewrite described below.}
\vspace{-0.3cm}
\end{table}

\smartpara{Engine support for \tsn and \isn}
\tsn and \isn reference the recursive \cte multiple times to select rows by $\mathit{snmode}$: mode $0$ supplies the accumulated relation, and mode $1$ supplies the delta.
Both use \sqlk{EXCEPT} to remove known tuples and \sqlk{EXISTS} to detect whether new tuples remain.
\tsn also uses an aggregate to compute the new iteration number from the working table.
SQL:1999 disallows these uses of recursive references.
DuckDB, Umbra, and Hyper accept both SQL translations as generated.
MonetDB (11.55) accepts \isn but completes only small inputs; ClickHouse (26.8) accepts it but fails to terminate because it evaluates the \sqlk{EXISTS} guard incorrectly.
PostgreSQL (16.15), MySQL (8.4), CockroachDB (23.2), and DataFusion (54.0) reject multiple recursive references, while MariaDB (11) and SQLite (3.45) reject the inner \sqlk{WITH}.
We did not test commercial engines such as SQL Server, Oracle, and Db2.

For PostgreSQL, we rewrite the recursive query to read the working table through a single inner \cte:
\begin{center}
\code{S\_R\_SN AS MATERIALIZED (SELECT * FROM R\_SN)}
\end{center}
Both translations read this materialized copy to select rows by mode; \tsn also uses it to compute the new iteration number.
Only its definition directly references the recursive \cte, so PostgreSQL's parser accepts the rewritten query.
The rewrite preserves the result provided that the copy is refreshed in every iteration; \sqlk{MATERIALIZED} requests that these reads share the copy.
This acceptance reflects PostgreSQL's parser behavior rather than a documented guarantee; DataFusion inlines the copy before checking and still rejects the query.
The copy supplies both views because \tsn and \isn store the accumulated relation alongside the delta.
It cannot supply accumulated state for \rsn: using a copy of its delta-only working table for both views would replace $\Delta \bowtie A$ with $\Delta \bowtie \Delta$ and miss derivations.

\smartpara{Accumulated state} The \rsn SQL translation needs direct access to the accumulated relation, which DuckDB and Umbra provide among the engines we tested.
For a fused group, it also reads the working table through a separate local rule for each member.
\system uses these existing features without adding SQL constructs or modifying the engine, unlike approaches that extend the engine's recursion support~\cite{hirn2023fix,LambrechtGBN25,MaterializeWMR}.

\smartpara{Engine assumptions} Some SQL translations rely on behavior we observed but found no documented guarantee for.
On Umbra v26.08 and DuckDB v1.5.6 and v1.6.0.dev365, \rsn relies on \sqlk{RECURRING}, exposing all rows produced before the current iteration.
We found no public documentation of Umbra's construct or of DuckDB's support for the qualifier with \sqlk{UNION} recursion.
The PostgreSQL rewrite likewise assumes that the materialized copy of the working table is refreshed in every iteration, as observed on version 16.15.

\smartpara{Deduplication} The compiler checks whether each branch needs \sqlk{SELECT DISTINCT} or whether the surrounding \sqlk{UNION} already removes duplicates.
It examines which variables appear in the output, accounting for equalities between variables and columns fixed to constants, such as fusion tags.
It omits duplicate removal only when it can prove it unnecessary, ensuring that each base-case query returns a set when its inputs are sets.
An optional optimization also replaces \sqlk{UNION} with \sqlk{UNION ALL} when the branches are individually duplicate-free and cannot produce overlapping results, which we leave for the future.

\subsection{Cost per Iteration}\label{sec:enc-cost}
The SQL translations expose different input cardinalities (Table~\ref{tab:encodings}): each moded local selects from $|A_i|+|\Delta_i|$ rows under \tsn and \isn, versus $|A_i|$ or $|\Delta_i|$ under \rsn.
These input cardinalities are measured before filtering by mode or member tag; actual work depends on join plans, shared results, and hash-table reuse.
\rsn explicitly subtracts known tuples unless the engine removes them through set-semantic recursion (Section~\ref{sec:opt-dedup}).
\tsn and \isn also re-emit accumulated state, producing $\sum_i(|A_i|+|\Delta_i|)$ rows before final projection and duplicate removal; memory usage depends on the engine.

If each iteration scans accumulated state and rebuilds hash tables, these operations cost roughly $\sum_{i=0}^{N-1}(b_i|A_i|+E_i)$, where $b_i$ counts full scans or copies and $E_i$ counts rows processed in hash-table builds, including repeated builds.
This estimates that overhead, not total evaluation time.
Indexes, as used by Souffl\'e, can avoid full scans but still incur probing, join, and duplicate-removal costs.
Repeated scans are especially costly with small deltas over many iterations.
Our results are consistent with this explanation: \code{cspa-httpd} adds 88.8M distinct tuples in 17 iterations, whereas Souffl\'e takes 834 iterations over 125M input facts on \code{ddisasm-z3} (Section~\ref{sec:exp-limits}); these counts do not measure derivations.
 
\section{Optimizations}\label{sec:opt}
Fusion lets SQL evaluate mutually recursive relations together, but adds a tag and any necessary padding to each tuple and includes every member's rules in each recursive iteration.
We reduce this overhead by inlining eligible relations to shrink the group (Section~\ref{sec:opt-inline}) and by using the engine's set-semantic recursion to remove known tuples, an optimization we call bag-to-set (Section~\ref{sec:opt-dedup}).
A heuristic uses the program's recursive structure and target engine to choose which optimizations to apply (Section~\ref{sec:opt-select}).

\subsection{Inlining (O1)}\label{sec:opt-inline}
Inlining removes eligible relations from a recursive group before fusion.
The compiler retains self-recursive members, which form the group's \emph{core}, and considers the others for inlining~\cite{tamaki1984unfold}.
To inline a relation, it replaces references to that relation with its defining rule bodies, substitutes the arguments, and renames local variables to avoid conflicts.
For eligible members, this preserves the results of the remaining relations while avoiding separate storage of the inlined relation.

For example, in \code{cspa} (Figure~\ref{fig:cspa}), inlining \rel{ValueAlias} into the \rel{MemoryAlias} rule reduces the group from three members to two.
The fused relation then stores tuples for two tags instead of three; its number of columns is unchanged.
Inlining can also shorten the fixed point because deriving a tuple through the removed member no longer requires a separate iteration.
On the three \code{cspa} datasets, \system takes 17--21 iterations after inlining, compared with Souffl\'e's 28--34 for the original group (Table~\ref{tab:bench}); their counts agree when both evaluate the same program.

The compiler applies three restrictions when choosing relations to inline.
It preserves program outputs, relations referenced from another \scc, and \code{.input} relations.
To limit code growth, it leaves a relation intact if it has several defining rules and is referenced several times: each substitution introduces alternatives that can multiply the number of rules.
Finally, it breaks cycles among otherwise eligible candidates by retaining the member whose inlining would add the most rules.
Even with these restrictions, inlining can introduce additional recursive body atoms and increase join work.
The heuristic in Section~\ref{sec:opt-select} therefore enables O1 only when it does not increase the recursive-join degree $K$.

\subsection{Bag-to-Set (O2)}\label{sec:opt-dedup}
The \rsn SQL translation in Figure~\ref{fig:rsn-sql} uses bag-semantic recursion: the engine appends each iteration's output to the accumulated table and passes it to the next iteration without removing duplicates.
The query therefore uses \sqlk{EXCEPT} to remove known tuples and deduplicate the new ones.
Both backends also support set-semantic recursion through Umbra's \sqlk{UNION RECURRING} and DuckDB's plain \sqlk{UNION}.
Here, the engine removes duplicates within each iteration's output and against the accumulated table, making the explicit subtraction unnecessary.
Bag-to-set replaces the bag-semantic form with the set-semantic form:
\[
\sqlk{UNION ALL RECURRING}\,(\,Q\ \sqlk{EXCEPT}\ \sqlk{RECURRING}\,)
\;\Longrightarrow\;\sqlk{UNION RECURRING}\,(\,Q\,)
\]
where $Q$ is the query evaluated in each recursive iteration; the DuckDB rewrite is analogous.
Both forms place the same set of new tuples in the next working table, provided the base-case query returns a set.
The compiler's duplicate-removal checks ensure this condition for set-valued inputs (Section~\ref{sec:enc-requirements}).

The two forms can produce different execution costs.
With explicit \sqlk{EXCEPT}, the optimizer plans an anti-join against the accumulated table.
With set-semantic recursion, the engine checks each candidate tuple against its own hash table of previously produced rows, inserting only new tuples.
For fused groups, these checks include the tag and any padding columns.
Which form is faster depends on the engine and the recursive group (Section~\ref{sec:exp-opt}).

\subsection{A Structural Selection Heuristic}\label{sec:opt-select}
\system chooses the optimizations using the program's recursive structure and target engine.
It measures $S$, the largest recursive group size, and $K$, the maximum number of recursive body atoms in a rule, on the normalized program before inlining.
On both engines, it enables O1 when $S \geq 3$ and a trial of inlining does not increase $K$.
It enables O2 on DuckDB for every program, and on Umbra only when $S = 1$, so no group requires fusion:
\begin{center}
\small
\begin{tabular}{l|cc}
\hline
 & DuckDB & Umbra \\
\hline
O1 (inlining)  & \multicolumn{2}{c}{$S \geq 3$ and no increase in $K$} \\
O2 (bag-to-set) & always & if $S = 1$ \\
\hline
\end{tabular}
\end{center}
Only O1 applies to the portable SQL translations, \tsn and \isn.
We chose the O2 rule from measurements on the eight main benchmark workloads in Table~\ref{tab:bench}.
The O1 rule comes from earlier experiments, where inlining field-points-to relations added recursive joins and slowed down the Doop programs (Section~\ref{sec:exp-limits}), motivating the check on $K$.
Section~\ref{sec:exp-opt} compares the heuristic's choices with the best measured combinations.
The heuristic does not consider input sizes or iteration counts: programs with the same $S$ and $K$ receive the same choice on a given engine even when their evaluation costs differ substantially.
Using input statistics or measurements from the first few iterations can improve these choices, which we leave for the future.
 
\section{Experimental Evaluation}\label{sec:exp}
Our evaluation addresses four questions:
\begin{itemize}[leftmargin=*]
  \item How does \system on unmodified SQL engines compare with dedicated \datalog engines and Umbra's native \datalog frontend in execution time and memory use? (Section~\ref{sec:exp-e2e})
  \item How do the SQL translations, semi-naive evaluation, and optimizations affect performance, and how well does the heuristic choose the optimizations? (Section~\ref{sec:exp-opt})
  \item Can the portable SQL translations run on Hyper and PostgreSQL, and how well do they perform? (Section~\ref{sec:exp-portable})
  \item Where does \system struggle with larger recursive groups, and why? (Section~\ref{sec:exp-limits})
\end{itemize}

\subsection{Experimental Setup}\label{sec:exp-setup}
\smartpara{Hardware and systems} All experiments run on a 16-core AMD Ryzen 9 5950X with two 8-core chiplets, SMT enabled, and 62\,GB of RAM under Linux 6.8.
Souffl\'e, built from commit ecfefac (60 commits after v2.4.1)~\cite{souffle}, runs in compiled mode with default B-tree relations.
Flowlog~\cite{flowlog}, which uses differential dataflow, is built from commit 1c3be66 with rustc 1.89.0.
Umbra v26.08~\cite{neumann2020umbra} provides a native frontend, \code{umbra.datalog()} (Umbra DL), that evaluates the Souffl\'e programs directly; we know of no published description of its evaluation strategy.
\system uses Umbra v26.08 and DuckDB 1.6.0.dev365~\cite{duckdb}, the latest version when measurements began.

\smartpara{Benchmarks} Table~\ref{tab:bench} lists eight main workloads covering four programs (Section~\ref{sec:nl-analyses}), with $1 \leq S \leq 3$ and $K \leq 3$, and four additional workloads.
\code{dyck} and \code{andersen} use single-relation non-linear recursion; \code{galen} and \code{cspa} also use mutual recursion.
The additional workloads have larger groups ($4 \leq S \leq 6$) and long fixed points (Section~\ref{sec:exp-limits}): ddisasm's def-use analysis~\cite{ddisasm} on two binaries and two slices of Doop's points-to analysis~\cite{bravenboer2009strictly}.
The Doop slices are its last recursive group with some relations precomputed (\code{doop-lscc}) and a smaller slice with a precomputed call graph (\code{doop-vpt}); both use inputs from the full analysis of DaCapo ANTLR.

All programs come from the Flowlog benchmark suite~\cite{flowlog}, as do all datasets except ANTLR: the Graspan graphs~\cite{graspan} shared by \code{dyck} and \code{cspa}, the GALEN ontology, synthetic Andersen constraints, and the two ddisasm binaries.
Among the suite's other programs, CC and SSSP use recursive aggregates; Reach, TC, SG, CSDA, CRDT, and the bipartiteness check are linear.
We also omit Polonius, whose only non-linear recursion is a transitive closure over a relation that also has input facts.

\begin{table}
\caption{Benchmark suite: eight main workloads (top) and four wide-group workloads (bottom). $S$: largest recursive \scc; $K$: maximum recursive-join degree (both before optimization); In/Out: input/output tuples; Rounds: iterations of the longest-running recursive group to its fixed point under optimizations (for the four wide-group workloads, Souffl\'e's count on the original program; \system's count equals Souffl\'e's wherever O1 leaves the program unchanged, as on \code{dyck}, \code{galen}, and \code{andersen}); $\sum|\Delta|$: distinct tuples added to the recursive group, over all its members, after the base round.}
\label{tab:bench}
\vspace{-0.3cm}
\footnotesize
\setlength{\tabcolsep}{3pt}
\begin{tabular}{lrrrlrrrr}
\hline
Program & \#Rules & $S$ & $K$ & Dataset & In & Out & Rounds & $\sum|\Delta|$ \\
\hline
\multirow{2}{*}{dyck} & \multirow{2}{*}{7} & \multirow{2}{*}{1} & \multirow{2}{*}{2} & kernel & 9.48M & 4.46M & 22 & 0.49M \\
 &  &  &  & pg & 4.68M & 3.85M & 21 & 1.85M \\
\hline
\multirow{3}{*}{cspa} & \multirow{3}{*}{10} & \multirow{3}{*}{3} & \multirow{3}{*}{3} & pg & 4.68M & 3.71M & 19 & 88.5M \\
 &  &  &  & linux & 9.48M & 5.51M & 21 & 11.1M \\
 &  &  &  & httpd & 1.51M & 1.37M & 17 & 88.8M \\
\hline
galen & 8 & 2 & 2 & galen & 0.98M & 7.56M & 33 & 23.5M \\
\hline
\multirow{2}{*}{andersen} & \multirow{2}{*}{4} & \multirow{2}{*}{1} & \multirow{2}{*}{2} & medium & 34.0M & 2.65M & 25 & 0.65M \\
 &  &  &  & large & 68.0M & 5.32M & 24 & 1.32M \\
\hline
\hline
\multirow{2}{*}{ddisasm} & \multirow{2}{*}{23} & \multirow{2}{*}{5} & \multirow{2}{*}{3} & cvc5 & 1.44M & 117 & 437 & -- \\
 &  &  &  & z3 & 125M & 0.24M & 834 & -- \\
\hline
doop-vpt & 12 & 4 & 2 & antlr & 6.85M & 42.3M & 73 & -- \\
doop-lscc & 17 & 6 & 2 & antlr & 7.73M & 42.3M & 150 & -- \\
\hline
\end{tabular}
 \vspace{-0.3cm}
\end{table}

\smartpara{Methodology} Unless stated otherwise, the \system columns use \rsn with the heuristic's optimizations (Section~\ref{sec:opt-select}), without manual tuning.
Every system in Tables~\ref{tab:e2e} and~\ref{tab:variants} uses 8 threads pinned to one chiplet's eight cores, with one hardware thread per core.
Other settings are defaults, except that Souffl\'e's profiler is enabled to exclude its loading time.
DuckDB limits its in-memory database to 80\% of RAM (50.1\,GB).
Umbra runs in a Docker container without a memory limit, but reports out-of-memory errors at about 25\,GB, or 40\% of RAM and half DuckDB's limit; changing its buffer size at runtime did not raise this limit.

Timing includes query planning and evaluation but excludes loading, SQL generation, and Souffl\'e's C++ compilation.
DuckDB and Umbra load inputs with \sqlk{COPY} into tables without keys or indexes, so input hash-table construction occurs inside the timed query.
We report medians of five executions after untimed warm-ups; the median spread is 1.0\%, and differences below 3.5\% count as run-to-run variation.
Each execution has a 600-second budget: TO denotes a timeout, OOM an engine out-of-memory error, and CR a crash.
All systems receive the same rules, atom order, and input files, and report only output cardinality.

\smartpara{Correctness checks} Differential tests run all three SQL translations on DuckDB, including both \rsn deduplication forms, as one query and as one view per \scc.
Complete results are checked against a naive oracle for linear programs and hand-computed fixed points for non-linear and mutually recursive programs.
Tests cover negation in non-linear rules, references to earlier \scc{}s under negation, and negation within fused groups.
All completed benchmark runs match Souffl\'e's output cardinality.

\smartpara{Scope of comparison} We do not evaluate host-program or stored-procedure loops that issue one statement per rule or iteration~\cite{hajiyev2006codequest,terracina2008,FanZZAKP19,SkvortsovXBL24}.
Such loops could use indexed accumulated tables to avoid repeated scans, but would forgo single-query execution (Section~\ref{sec:intro}).
Prior results differ: CodeQuest found stored-procedure loops faster than recursive \cte{}s on expensive SQL Server and DB2 queries~\cite{hajiyev2006codequest}, whereas Logica's loop was 17.4--20.5$\times$ slower than a single recursive query on DuckDB for linear programs~\cite{dl2sql}.
We leave a comparison on the same engines and non-linear programs for the future.

\subsection{Comparison with Datalog Engines}\label{sec:exp-e2e}

\begin{table}
\caption{Evaluation time (seconds, 8 threads, medians of five executions, excluding loading and compilation). Sched.\ is the best of Souffl\'e's default, profile-guided, and \code{.plan} schedules; Umbra DL is Umbra's native \datalog frontend. Green shading ranks the three fastest times per row, equal times sharing a shade, where differences below 3.5\% are run-to-run variation; TO exceeded the 600\,s budget, and OOM is the engine's out-of-memory error, for Umbra and Umbra DL at about 25\,GB. The last rows give the geometric-mean speedup over Souffl\'e's default and best schedule on the eight main workloads (Umbra DL: on the six it completes). Dotted underlines and pale red shading mark failed runs.}
\label{tab:e2e}
\vspace{-0.3cm}
\centering
\footnotesize
\setlength{\tabcolsep}{2pt}
\begin{tabular}{l|r|r|r|r|r|r}
\hline
\multirow{2}{*}{Workload} & Souffl\'e & Souffl\'e & \multirow{2}{*}{Flowlog} & Umbra & \system & \system \\
 & Default & Sched. & & DL & DuckDB & Umbra \\
\hline
dyck-kernel & 4.60 & 3.92 & \rankthree{1.76} & \rankone{1.54} & 4.45 & \ranktwo{1.72} \\
dyck-pg & 3.39 & 2.89 & \rankone{1.22} & \ranktwo{1.44} & 3.14 & \rankthree{1.56} \\
cspa-pg & \rankthree{45.43} & \rankthree{45.43} & 47.49 & \failurecell{OOM} & \ranktwo{30.84} & \rankone{14.47} \\
cspa-linux & \rankthree{9.99} & \rankthree{9.99} & \ranktwo{9.50} & 36.80 & 23.02 & \rankone{7.98} \\
cspa-httpd & \rankthree{38.21} & \rankthree{38.21} & 46.86 & \failurecell{OOM} & \ranktwo{21.09} & \rankone{10.86} \\
galen & 26.11 & 24.49 & \ranktwo{15.10} & \rankthree{18.41} & 32.97 & \rankone{13.08} \\
andersen-m & 31.70 & 2.87 & \rankone{1.47} & \rankthree{2.28} & 3.68 & \ranktwo{2.03} \\
andersen-l & 72.73 & 6.69 & \rankone{3.06} & \rankthree{4.59} & 7.53 & \ranktwo{3.96} \\
\hline
ddisasm-cvc5 & \rankthree{13.19} & \ranktwo{13.02} & 75.84 & \failurecell{OOM} & \failurecell{TO} & \rankone{12.45} \\
ddisasm-z3 & \ranktwo{40.18} & \rankone{39.16} & \rankthree{96.07} & \failurecell{OOM} & \failurecell{TO} & 576.48 \\
doop-vpt & \rankone{18.87} & \rankone{18.87} & \rankthree{37.25} & \failurecell{OOM} & \ranktwo{32.72} & \failurecell{OOM} \\
doop-lscc & \rankone{21.99} & \rankone{21.99} & \ranktwo{41.49} & \failurecell{OOM} & 247.47 & \rankthree{88.97} \\
\hline
\multicolumn{3}{l|}{Geomean speedup vs.\ default} & 2.92$\times$ & 2.90$\times$ (6) & 1.74$\times$ & 3.83$\times$ \\
\multicolumn{3}{l|}{Geomean speedup vs.\ sched.} & 1.53$\times$ & 1.23$\times$ (6) & 0.91$\times$ & 2.01$\times$ \\
\hline
\end{tabular}
 \vspace{-0.4cm}
\end{table}

Table~\ref{tab:e2e} compares all twelve workloads at 8 threads. We focus on the eight main workloads; Section~\ref{sec:exp-limits} analyzes the four larger-group workloads.

\smartpara{Comparison with Souffl\'e} On Umbra, \system outperforms Souffl\'e's default schedule on all eight main workloads, by 1.25$\times$ (\code{cspa-linux}) to 18.35$\times$ (\code{andersen-l}).
The geometric mean speedup is 3.83$\times$, or 2.33$\times$ without the two \code{andersen} workloads.
On the mutually recursive programs, \code{cspa} and \code{galen}, \system on Umbra is the fastest system, with speedups of 1.25--3.52$\times$ over Souffl\'e's default schedule and 1.15--4.31$\times$ over Flowlog.
One possible contributor is Souffl\'e's single-threaded merge into accumulated relations.

\smartpara{Effect of Souffl\'e's schedule} Souffl\'e's default schedule joins body atoms in program order.
The SQL engines instead start the join from the delta.
We also tested Souffl\'e's profile-guided scheduler (\code{--auto-schedule}
) and delta-first \code{.plan} directives.
Against the best of the three schedules on each workload (Sched.\ in Table~\ref{tab:e2e}), \system on Umbra still wins all eight, by 1.25--3.52$\times$, with a geometric mean of 2.01$\times$.

\smartpara{Comparison with Flowlog} Flowlog is fastest on three of the four single-relation workloads: \code{dyck-pg} and both \code{andersen} datasets.
On these, \system on Umbra achieves 0.72--0.78$\times$ Flowlog's speed.
On \code{dyck-kernel}, its 1.02$\times$ advantage is within our variation threshold; Umbra DL is 1.12$\times$ faster than \system.
Across the eight main workloads, \system on Umbra achieves a geometric mean speedup of 1.31$\times$ over Flowlog.

\smartpara{Comparison with Umbra's native frontend} Umbra DL holds the engine and data fixed while changing the \datalog translation.
It is faster on both \code{dyck} workloads, by 1.08--1.12$\times$.
\system is faster on the other four workloads Umbra DL completes: by 1.12--1.16$\times$ on \code{andersen}, 1.41$\times$ on \code{galen}, and 4.61$\times$ on \code{cspa-linux}.
It also completes the two remaining \code{cspa} workloads, where Umbra DL runs out of memory.
Over the six completed workloads, geometric mean speedups over Souffl\'e's default schedule are 4.01$\times$ for \system and 2.90$\times$ for Umbra DL.
\system may expose delta computations more effectively to Umbra's optimizer, but the frontend's undocumented strategy prevents a firm explanation.

\smartpara{\system on DuckDB} DuckDB completes all eight main workloads, with lower median times than Souffl\'e's default schedule on six.
Speedups range from 1.03$\times$ and 1.08$\times$ on \code{dyck} to 9.67$\times$ on \code{andersen-l}; the 1.03$\times$ difference is within our variation threshold.
DuckDB trails on \code{cspa-linux} and \code{galen}, at 0.43$\times$ and 0.79$\times$ Souffl\'e's speed, for an overall geometric mean speedup of 1.74$\times$.
Against Souffl\'e's best schedule, it wins only \code{cspa-pg} and \code{cspa-httpd}, with a geometric mean of 0.91$\times$.
Both backends use \rsn, differing in SQL syntax and duplicate removal for fused groups. The latter changes Umbra's time by at most 1.3$\times$, suggesting that execution accounts for much of its 1.8--2.9$\times$ advantage over DuckDB.

\smartpara{Results across all twelve workloads} \system on Umbra beats both Souffl\'e schedules on nine workloads, trails on \code{ddisasm-z3} and \code{doop-lscc}, and runs out of memory on \code{doop-vpt}.
Across the eleven it completes, its geometric mean speedups over the default and best schedules are 1.84$\times$ and 1.15$\times$.
Flowlog completes all twelve, achieving 1.47$\times$ over Souffl\'e's default schedule, or 1.62$\times$ on the same eleven completed by \system on Umbra.
DuckDB times out on both ddisasm workloads; Umbra DL completes only six workloads.
Section~\ref{sec:exp-limits} examines the larger-group results.

\smartpara{Memory} On the eight main workloads, \system peaks at 2.6--12\,GB on Umbra and 1.4--8\,GB on DuckDB, compared with 0.3--10\,GB for Souffl\'e and 0.8--17\,GB for Flowlog.
Flowlog reaches 29\,GB on \code{ddisasm-z3}.
Umbra DL uses 1.3--2.1$\times$ as much memory as \system on Umbra; their out-of-memory failures occur at 19--26\,GB, near the limit described in Section~\ref{sec:exp-setup}.

\smartpara{Thread scaling} Increasing from one to eight threads on \code{galen}, \code{cspa-httpd}, and \code{andersen-l} speeds up Souffl\'e's default schedule by 3.1--7.2$\times$, Flowlog by 5.1--6.1$\times$, \system on Umbra by 2.6--3.6$\times$, and Umbra DL by 1.9--3.5$\times$.
At one thread, \system on Umbra is faster than both dedicated engines on all three: for example, \code{andersen-l} takes 14.1 seconds, compared with Flowlog's 18.8 and Souffl\'e's 525 with its default schedule.

\subsection{Impact of the SQL Translations and Optimizations}\label{sec:exp-opt}

\begin{table}
\caption{Evaluation time (seconds, 8 threads, medians of five executions) of the SQL translations and optimizations. \rsn is shown unoptimized (none), with inlining (O1), bag-to-set (O2), or both; \tsn, \isn, and Naive (every recursive body atom reads the accumulated relation) carry O1; Sel.\ is the heuristic's choice. Green shading ranks the six SQL translation columns per row, where differences below 3.5\% are run-to-run variation; OOM is Umbra's out-of-memory error. Dotted underlines and pale red shading mark failed runs.}
\label{tab:variants}
\footnotesize
\setlength{\tabcolsep}{2.1pt}
\begin{tabular}{ll|rr|rrrr|r|r}
\hline
Backend & Workload & \multicolumn{2}{c|}{portable} & \multicolumn{4}{c|}{RSN} & & \\
 & & TSN & ISN & none & O1 & O2 & O1+O2 & Naive & Sel. \\
\hline
\multirow{8}{*}{DuckDB} & dyck-kernel & 9.28 & 8.65 & \ranktwo{4.35} & \rankone{4.30} & 4.49 & \rankthree{4.45} & 5.82 & \rankthree{4.45} \\
 & dyck-pg & 6.70 & 6.55 & \rankthree{3.10} & \ranktwo{3.06} & \rankone{3.03} & 3.14 & 5.65 & 3.14 \\
 & cspa-pg & 101.90 & 100.87 & 286.32 & \ranktwo{55.15} & \rankthree{71.42} & \rankone{30.84} & 88.23 & \rankone{30.84} \\
 & cspa-linux & 44.81 & \rankthree{44.47} & 55.56 & \ranktwo{28.08} & \ranktwo{28.08} & \rankone{23.02} & 38.48 & \rankone{23.02} \\
 & cspa-httpd & 77.54 & 75.91 & 264.39 & \ranktwo{43.25} & \rankthree{57.56} & \rankone{21.09} & 79.41 & \rankone{21.09} \\
 & galen & 74.49 & 72.87 & 39.93 & \rankthree{39.83} & \ranktwo{33.29} & \rankone{32.97} & 162.01 & \rankone{32.97} \\
 & andersen-m & 8.92 & 6.85 & 3.80 & \rankthree{3.77} & \ranktwo{3.70} & \rankone{3.68} & 4.46 & \rankone{3.68} \\
 & andersen-l & 19.46 & 13.78 & \ranktwo{7.61} & \rankthree{7.64} & 7.68 & \rankone{7.53} & 8.93 & \rankone{7.53} \\
\hline
\multirow{8}{*}{Umbra} & dyck-kernel & 5.44 & 3.58 & \rankthree{2.59} & 2.64 & \rankone{1.70} & \ranktwo{1.72} & 3.83 & \ranktwo{1.72} \\
 & dyck-pg & 3.87 & 2.47 & \rankthree{2.36} & \ranktwo{2.35} & \rankone{1.56} & \rankone{1.56} & 3.98 & \rankone{1.56} \\
 & cspa-pg & \failurecell{OOM} & \failurecell{OOM} & \failurecell{OOM} & \rankone{14.47} & \failurecell{OOM} & \ranktwo{16.82} & 51.19 & \rankone{14.47} \\
 & cspa-linux & 18.39 & 22.14 & \rankthree{17.16} & \ranktwo{7.98} & 23.51 & \rankone{7.77} & 22.46 & \ranktwo{7.98} \\
 & cspa-httpd & \failurecell{OOM} & \failurecell{OOM} & \rankthree{61.03} & \rankone{10.86} & \failurecell{OOM} & \ranktwo{11.36} & 41.25 & \rankone{10.86} \\
 & galen & \failurecell{OOM} & \failurecell{OOM} & \rankone{13.05} & \ranktwo{13.08} & \rankthree{16.81} & 16.85 & 61.08 & \ranktwo{13.08} \\
 & andersen-m & 4.39 & 5.22 & \rankthree{2.86} & \ranktwo{2.85} & \rankone{2.03} & \rankone{2.03} & 3.56 & \rankone{2.03} \\
 & andersen-l & 10.78 & 8.41 & 4.77 & \rankthree{4.76} & \ranktwo{3.97} & \rankone{3.96} & 5.92 & \rankone{3.96} \\
\hline
\end{tabular}
 \vspace{-0.4cm}
\end{table}

Table~\ref{tab:variants} compares SQL translations and optimizations on the eight main workloads, including naive evaluation for comparison.

\smartpara{Access to accumulated state} The portable SQL translations are slower than the selected \rsn configuration on every completed run.
\isn takes 1.83--3.60$\times$ as long on DuckDB (geometric mean 2.27$\times$) and 1.58--2.78$\times$ on Umbra (2.18$\times$ over the five workloads it completes).
Across all iterations, \isn emits 12--28$\times$ as many rows as the final relation contains.
On Umbra, both \isn and \tsn run out of memory on \code{cspa-pg}, \code{cspa-httpd}, and \code{galen}, reaching 21--25\,GB where \rsn peaks at 5--12\,GB; DuckDB completes these runs by spilling to disk.
Even naive evaluation with direct access to accumulated state is 1.14--1.54$\times$ faster than \isn on six of the eight DuckDB workloads.

\smartpara{Cost of iteration tracking} On DuckDB, \tsn takes 1--41\% longer than \isn, with a geometric mean ratio of 1.10$\times$.
On Umbra, it takes 1.52--1.57$\times$ as long on \code{dyck} and 1.28$\times$ on \code{andersen-l}, but only 0.83--0.84$\times$ as long on \code{cspa-linux} and \code{andersen-m}.
For \code{andersen-m}, \sqlk{EXPLAIN ANALYZE} shows that under \isn, Umbra estimates each working-table view at 20M rows and joins \rel{Load} with the accumulated relation before the delta, producing 33M intermediate rows for 0.15M results.
Under \tsn, the filter makes the delta the smallest estimated input and changes the join order.

\smartpara{Benefit of semi-naive evaluation} Naive queries read accumulated relations for all recursive body atoms and use set-semantic recursion to ensure termination.
Compared with the selected semi-naive configuration, they take 1.19--4.91$\times$ as long on DuckDB (geometric mean 2.04$\times$) and 1.49--4.67$\times$ on Umbra (2.68$\times$).
The largest penalties occur on \code{galen} and \code{cspa}. On larger recursive groups, naive evaluation also times out on two completed Umbra runs.

\smartpara{Inlining} Among the main workloads, O1 changes only \code{cspa}, reducing its recursive group from three members to two.
Elsewhere, O1 makes no change, and timings differ by at most 3.5\%.
With set-semantic recursion, inlining speeds up DuckDB's \code{cspa} runs by 1.22--2.73$\times$.
With explicit \sqlk{EXCEPT}, it speeds up Umbra by 2.15--5.62$\times$ on the two runs that complete without it, and allows \code{cspa-pg} to finish in 14.5 seconds instead of running out of memory.
Inlining eliminates storage for one member and reduces iteration counts (Section~\ref{sec:opt-inline}).

\smartpara{Bag-to-set} On DuckDB, with O1 enabled, O2 speeds up \code{cspa-pg}, \code{cspa-linux}, and \code{cspa-httpd} by 1.79$\times$, 1.22$\times$, and 2.05$\times$, respectively, and \code{galen} by 1.21$\times$.
On the single-relation workloads, which take under 8 seconds, it is at most 4\% slower than explicit \sqlk{EXCEPT}.
Umbra favors set-semantic recursion for single-relation programs: O2 speeds up \code{dyck} by 1.51--1.54$\times$ and \code{andersen} by 1.20--1.40$\times$.
For fused groups, explicit subtraction is faster by 1.29$\times$ on \code{galen} and 1.16$\times$ on \code{cspa-pg}, and is within 5\% of set-semantic recursion on the other two \code{cspa} workloads.

\smartpara{Selection heuristic} The heuristic enables O1 for \code{cspa}, the only main program with $S \geq 3$, and O2 always on DuckDB but only for $S = 1$ on Umbra.
Where O1 leaves the program unchanged, Table~\ref{tab:variants} reports the O1 measurement for the selected configuration.
On the eight main workloads, selected times are within 3\% of the best on Umbra and 4\% on DuckDB, with no avoidable failures.
It is less reliable on larger recursive groups, missing the best Umbra combination on three of the four workloads (Section~\ref{sec:exp-limits}).

\subsection{Portability of the SQL Translations}\label{sec:exp-portable}

\begin{table}
\caption{\isn and \tsn over synthetic inputs (seconds, one timed run without warm-up; 8 threads for Hyper and DuckDB, whereas PostgreSQL evaluates a recursive \cte on one thread, after the rewrite of Section~\ref{sec:enc-requirements} and with \code{work\_mem} at 2\,GB). $|$Out$|$ is the output cardinality, which every completed run matches; TO is a 600\,s timeout. Dotted underlines and pale red shading mark failed runs.}
\label{tab:portable}
\vspace{-0.3cm}
\footnotesize
\setlength{\tabcolsep}{3.5pt}
\begin{tabular}{lr|rrr|rrr}
\hline
 & & \multicolumn{3}{c|}{ISN} & \multicolumn{3}{c}{TSN} \\
Dataset & $|$Out$|$ & DuckDB & Postgres & Hyper & DuckDB & Postgres & Hyper \\
\hline
dyck-s & 1,578 & 0.07 & 0.04 & 0.06 & 0.05 & 0.17 & 0.08 \\
dyck-m & 10,505 & 0.04 & 0.24 & 0.17 & 0.04 & 6.08 & 0.18 \\
dyck-l & 107,136 & 0.36 & 5.86 & 10.97 & 0.34 & \failurecell{TO} & 10.43 \\
\hline
cspa-s & 946 & 0.07 & 0.66 & 0.08 & 0.03 & 0.65 & 0.09 \\
cspa-m & 10,276 & 0.06 & 0.31 & 0.15 & 0.06 & \failurecell{TO} & 0.19 \\
cspa-l & 104,197 & 0.33 & 3.80 & 1.66 & 0.26 & \failurecell{TO} & 1.67 \\
\hline
galen-s & 2,446 & 0.05 & 2.18 & 0.07 & 0.05 & 2.38 & 0.09 \\
galen-m & 10,092 & 0.13 & 105.40 & 1.30 & 0.14 & 107.31 & 1.33 \\
galen-l & 112,923 & 1.92 & \failurecell{TO} & 160.15 & 1.95 & \failurecell{TO} & 162.95 \\
\hline
andersen-s & 2,543 & 0.03 & 0.06 & 0.06 & 0.04 & 0.18 & 0.07 \\
andersen-m & 8,761 & 0.03 & 0.15 & 0.07 & 0.07 & 1.56 & 0.08 \\
andersen-l & 92,648 & 0.16 & 1.98 & 6.43 & 0.17 & 168.17 & 6.60 \\
\hline
\end{tabular}
 \vspace{-0.4cm}
\end{table}

Each \isn and \tsn SQL translation runs unchanged on DuckDB, Umbra, and Tableau Hyper (API 0.0.26558, from the HyPer lineage), and on PostgreSQL 16.15 after the rewrite in Section~\ref{sec:enc-requirements}.
We compare Hyper and PostgreSQL, which lack direct access to accumulated state, against DuckDB.

\smartpara{Real inputs} On the eight main workloads in Table~\ref{tab:bench}, PostgreSQL completes \isn on the four single-relation workloads in 143--279 seconds and times out on \code{cspa} and \code{galen}.
The completed runs take 20--30$\times$ DuckDB's time, with PostgreSQL using one thread and DuckDB eight.
Hyper, with preemption-based cancellation disabled, completes \code{dyck-kernel} and \code{andersen-m} under both SQL translations in 400--588 seconds, 50--63$\times$ DuckDB's time, and times out on the other six workloads.
Larger recursive groups also expose failures in DuckDB's portable SQL translations: \tsn causes a segmentation fault on \code{ddisasm-z3}, both translations encounter an internal error on \code{doop-vpt}, and \code{doop-lscc} runs out of memory.

\smartpara{Synthetic inputs} Table~\ref{tab:portable} uses three seeded random inputs per program, with 100--36,000 facts producing roughly 1K, 10K, and 100K tuples. Its caption gives the timing protocol.
Hyper completes all 24 configurations and PostgreSQL 19.
PostgreSQL times out on \code{galen-l} under both translations and on \code{dyck-l}, \code{cspa-m}, and \code{cspa-l} under \tsn.
All 43 completed single-query runs match Souffl\'e's output cardinality.

\smartpara{Hyper} With \isn, Hyper completes every small and medium input within 1.3 seconds.
Large inputs take 5--83$\times$ DuckDB's time: the 113K-tuple \code{galen} result takes 160 seconds versus 1.9.
The iteration bookkeeping in \tsn adds at most 0.04 seconds on small and medium inputs and 3\% on large inputs.

\smartpara{PostgreSQL} With \isn, the medium \code{dyck}, \code{cspa}, and \code{andersen} inputs finish within 0.31 seconds; the large inputs take 12--16$\times$ DuckDB's eight-thread times.
\code{galen}, which joins the ternary \rel{OutQ} relation with itself, is harder: the medium input takes 105 seconds and the large input times out.
With \tsn, completed \code{dyck} and \code{andersen} runs take 3--85$\times$ as long as with \isn.
It also times out on \code{dyck-l}, \code{cspa-m}, and \code{cspa-l}, where \isn takes 0.3--5.9 seconds.
The aggregate-dependent filter $\mathit{iter} = k-1$ leads the planner to estimate one row per moded view and choose a nested-loop join, costing roughly $|\Delta|\cdot|A|$ comparisons per iteration. \isn has no such filter and retains hash joins.

These results favor \isn on Hyper and PostgreSQL, though \rsn remains substantially faster on the main workloads where available.

\subsection{Wide Recursive Groups}\label{sec:exp-limits}
With the selected optimizations, \system on Umbra beats Souffl\'e on only one of the four workloads with larger recursive groups (Table~\ref{tab:e2e}).
These workloads expose limits in both the SQL translations and the selection heuristic.

\smartpara{Number of iterations to convergence} The ddisasm def-use analysis~\cite{ddisasm} has a five-member recursive group with $K = 3$ and takes hundreds of iterations in Souffl\'e; all negated atoms refer to input relations.
On \code{ddisasm-cvc5}, the selected Umbra configuration, O1 with explicit \sqlk{EXCEPT}, takes 12.45 seconds, ahead of Souffl\'e and Flowlog.
Its five runs take 12.33--12.47 seconds, compared with 12.78--13.13 for Souffl\'e's best schedule; the fastest Umbra combination, O1+O2, takes 10.33 seconds.
On \code{ddisasm-z3}, with 125M input facts, three of the four Umbra combinations complete.
The selected one takes 576 seconds, with every run finishing within 578 seconds, while unoptimized \rsn with explicit \sqlk{EXCEPT} takes 465 seconds.
Both trail Souffl\'e's 40 seconds and Flowlog's 96 seconds.
DuckDB times out on both binaries under every tested combination.
No optimization combination closes the gap on z3, consistent with the cost of repeated evaluation over a large group and input across hundreds of iterations.

\smartpara{Large outputs} The two Doop slices~\cite{bravenboer2009strictly} derive 42M tuples on ANTLR: \code{doop-vpt} uses a four-member group and a precomputed call graph, while \code{doop-lscc} uses a six-member group and derives the call graph during evaluation.
Souffl\'e and Flowlog complete both in 19--41 seconds.
With the selected optimizations, DuckDB takes 33 seconds on \code{doop-vpt} and 247 on \code{doop-lscc}; Umbra runs out of memory on the former and takes 89 seconds on the latter.
DuckDB's \sqlk{EXPLAIN ANALYZE} identifies repeated scans of accumulated state: 21 billion rows on \code{doop-vpt}, whose original group takes 73 iterations in Souffl\'e.
This illustrates the overhead described in Section~\ref{sec:enc-cost}, which indexed access can help avoid.
On Umbra, \code{doop-vpt} completes only with O1, taking 46 seconds at best, while \code{doop-lscc} completes only without it.
The heuristic disables O1 on both because it increases $K$, thereby missing the only completing choices on \code{doop-vpt}.

The generated SQL remains small: 7.6--12.9\,KB with 9--20 \sqlk{SELECT} branches in the largest recursive group, compared with 2.8\,KB and 8 branches for \code{cspa}.
The difficulty is execution over large accumulated relations and inputs for many iterations, rather than query size.
Although we have not measured the cost model's terms separately, the results motivate choosing SQL translations and optimizations using cost estimates.
 
\section{Related Work}\label{sec:related}
We discuss dedicated \datalog engines, evaluation on relational systems, extensions to SQL recursion, and the program transformations underlying \system.

\smartpara{Datalog engines} Souffl\'e~\cite{souffle} compiles \datalog into specialized parallel C++ for program analysis.
Flan~\cite{flan} generates a compiler by specializing an interpreter, while other engines target GPUs~\cite{SunSGMK25}.
Flowlog~\cite{flowlog} uses differential dataflow; DBSP~\cite{BudiuCMRT23} provides a formal framework for incremental computation.
Ascent and BYODS~\cite{SahebolamriBMM23} support user-provided data structures, and Flix~\cite{flix} supports lattice semantics.
LogicBlox~\cite{aref2015design} and its successor Rel~\cite{aref2025rel} provide commercial platforms based on languages derived from \datalog.
\system evaluates \datalog through an unmodified SQL engine, reusing its optimizer and execution machinery.

\smartpara{Datalog on relational engines} The standard translation maps \idb relations to \cte{}s ordered by their dependencies~\cite{ceri1989you,abiteboul1995foundations,GreenHLZ13}, but does not directly handle non-linear recursion (Section~\ref{sec:nl-gap}).
Ordonez's recursive SQL optimizations~\cite{ordonez2005optimizing,ordonez2010optimization}, DLSQL~\cite{dl2sql}, and CaQL~\cite{herlihy2025static} also focus on linear recursion.
Work on language-integrated recursive queries identifies SQL's limited support for mutual recursion as a central obstacle~\cite{herlihy2026lir}.
CodeQuest~\cite{hajiyev2006codequest} evaluates source-code queries on SQL Server and DB2 using either recursive \cte{}s or naive and semi-naive loops in stored procedures.
It found stored procedures faster on expensive queries over large code bases, including cases where bag-semantic recursion did not terminate.

Several systems support general recursion without relying on recursive \cte{}s.
DLV$^{DB}$~\cite{terracina2008} implements differential semi-naive evaluation of non-linear and mutually recursive rules through non-recursive SQL statements.
RecStep~\cite{FanZZAKP19} issues one query per rule and iteration to a parallel relational system, while Logica~\cite{SkvortsovXBL24} uses fixed-depth expansion or an external loop.
BigDatalog~\cite{shkapsky2016big} and RaSQL~\cite{gu2019rasql} evaluate recursion, including recursive aggregates, on Spark. 
Raqlet~\cite{raqlet} outlines a compilation framework spanning Cypher, \datalog, and SQL.
Similarly, Hojabr~\cite{shaikhha2025hojabr} uses extensions of Datalog to translate data analytics languages to each other.
\system's contribution is to evaluate non-linear and mutually recursive \datalog within a single query on an unmodified engine.

\smartpara{Recursion in SQL engines} SQL:1999 limits recursive \cte{}s to linear recursion~\cite{sql1999,eisenberg1999sql}.
Hirn and Grust extend this model with keyed updates to the accumulated table and access to it through \sqlk{RECURRING} during each iteration~\cite{hirn2023fix}; DuckDB provides related functionality through \sqlk{USING KEY}~\cite{BambergHG25}.
Trampoline-style iteration further generalizes recursive query evaluation~\cite{LambrechtGBN25}.
Materialize supports \sqlk{WITH MUTUALLY RECURSIVE} through differential dataflow~\cite{MaterializeWMR}, also used by our Flowlog baseline.
MariaDB supports mutual recursion and, outside its standard-compliant mode, non-linear recursion~\cite{shalygina2017}.
Other work translates PL/SQL and Python UDFs into recursive SQL~\cite{HirnG21,FischerHG24}. PyTond~\cite{shahrokhi2024pytond} leverages a Datalog-inspired intermediate language to translate Python data science code to non-recursive SQL. 
\system follows this compilation approach: \tsn and \isn express semi-naive evaluation within a single \sqlk{WITH RECURSIVE} query.
Its \rsn SQL translation also takes advantage of engine extensions that expose accumulated state.

\smartpara{Compile-time semi-naive evaluation} Our expansion builds on classical semi-naive evaluation~\cite{bancilhon1985naive,BancilhonR86} and its extension to rules with multiple recursive body atoms~\cite{balbin1987generalization}.
Performing this transformation at compile time is established practice: Souffl\'e generates delta and newly derived versions of recursive relations~\cite{souffle}, Ascent generates semi-naive code during macro expansion~\cite{SahebolamriGM22,SahebolamriBMM23}, and Datafun formalizes the transformation with a correctness proof~\cite{ArntzeniusK20}.
\system combines these established transformations with SQL translations that make both delta and accumulated relations available within an unmodified engine's recursive evaluation.

\section{Conclusion}\label{sec:conclusion}

\system brings non-linear and mutually recursive \datalog with stratified negation to unmodified relational engines through a single SQL query.
It combines compile-time semi-naive evaluation and fusion with three SQL translations that make both delta and accumulated relations available during recursion.
On Umbra, it outperforms Souffl\'e on all eight main workloads, with geometric mean speedups of 3.83$\times$ over the default schedule and 2.01$\times$ over the best schedule.
These results show that a relational engine can be competitive with dedicated \datalog engines, while the portable SQL translations extend single-query evaluation to other engines such as Hyper and PostgreSQL.

The evaluation also shows where this approach needs improvement.
Direct access to accumulated state substantially improves performance, but large recursive groups and many iterations to convergence can still make repeated processing expensive.
Engine failures and poor query plans further limit portability in practice.
The results therefore identify where SQL engines need to improve to become effective \datalog evaluators across a broader range of workloads: reliable recursion support, better planning for recursive queries, and efficient access to accumulated state.
These findings motivate cost-based selection of SQL translations and optimizations, better reuse of data structures across iterations, and a comparison with indexed, externally driven evaluation on the same engines.

\balance
\bibliographystyle{ACM-Reference-Format}
\bibliography{refs}

%%% -*-BibTeX-*-
%%% Do NOT edit. File created by BibTeX with style
%%% ACM-Reference-Format-Journals [18-Jan-2012].

\begin{thebibliography}{55}

%%% ====================================================================
%%% NOTE TO THE USER: you can override these defaults by providing
%%% customized versions of any of these macros before the \bibliography
%%% command.  Each of them MUST provide its own final punctuation,
%%% except for \shownote{}, \showDOI{}, and \showURL{}.  The latter two
%%% do not use final punctuation, in order to avoid confusing it with
%%% the Web address.
%%%
%%% To suppress output of a particular field, define its macro to expand
%%% to an empty string, or better, \unskip, like this:
%%%
%%% \newcommand{\showDOI}[1]{\unskip}   % LaTeX syntax
%%%
%%% \def \showDOI #1{\unskip}           % plain TeX syntax
%%%
%%% ====================================================================

\ifx \showCODEN    \undefined \def \showCODEN     #1{\unskip}     \fi
\ifx \showDOI      \undefined \def \showDOI       #1{#1}\fi
\ifx \showISBNx    \undefined \def \showISBNx     #1{\unskip}     \fi
\ifx \showISBNxiii \undefined \def \showISBNxiii  #1{\unskip}     \fi
\ifx \showISSN     \undefined \def \showISSN      #1{\unskip}     \fi
\ifx \showLCCN     \undefined \def \showLCCN      #1{\unskip}     \fi
\ifx \shownote     \undefined \def \shownote      #1{#1}          \fi
\ifx \showarticletitle \undefined \def \showarticletitle #1{#1}   \fi
\ifx \showURL      \undefined \def \showURL       {\relax}        \fi
% The following commands are used for tagged output and should be
% invisible to TeX
\providecommand\bibfield[2]{#2}
\providecommand\bibinfo[2]{#2}
\providecommand\natexlab[1]{#1}
\providecommand\showeprint[2][]{arXiv:#2}

\bibitem[Abeysinghe et~al\mbox{.}(2024)]%
        {flan}
\bibfield{author}{\bibinfo{person}{Supun Abeysinghe}, \bibinfo{person}{Anxhelo
  Xhebraj}, {and} \bibinfo{person}{Tiark Rompf}.}
  \bibinfo{year}{2024}\natexlab{}.
\newblock \showarticletitle{{Flan}: An Expressive and Efficient {Datalog}
  Compiler for Program Analysis}.
\newblock \bibinfo{journal}{\emph{Proceedings of the ACM on Programming
  Languages}} \bibinfo{volume}{8}, \bibinfo{number}{POPL}
  (\bibinfo{year}{2024}), \bibinfo{pages}{2577--2609}.
\newblock
\urldef\tempurl%
\url{https://doi.org/10.1145/3632928}
\showDOI{\tempurl}


\bibitem[Abiteboul et~al\mbox{.}(1995)]%
        {abiteboul1995foundations}
\bibfield{author}{\bibinfo{person}{Serge Abiteboul}, \bibinfo{person}{Richard
  Hull}, {and} \bibinfo{person}{Victor Vianu}.}
  \bibinfo{year}{1995}\natexlab{}.
\newblock \bibinfo{booktitle}{\emph{Foundations of Databases}}.
\newblock \bibinfo{publisher}{Addison-Wesley}.
\newblock


\bibitem[Afrati et~al\mbox{.}(2003)]%
        {afrati2003linearizability}
\bibfield{author}{\bibinfo{person}{Foto Afrati}, \bibinfo{person}{Manolis
  Gergatsoulis}, {and} \bibinfo{person}{Francesca Toni}.}
  \bibinfo{year}{2003}\natexlab{}.
\newblock \showarticletitle{Linearisability on {Datalog} programs}.
\newblock \bibinfo{journal}{\emph{Theoretical Computer Science}}
  \bibinfo{volume}{308}, \bibinfo{number}{1--3} (\bibinfo{year}{2003}),
  \bibinfo{pages}{199--226}.
\newblock


\bibitem[Andersen(1994)]%
        {andersen1994program}
\bibfield{author}{\bibinfo{person}{Lars~Ole Andersen}.}
  \bibinfo{year}{1994}\natexlab{}.
\newblock \emph{\bibinfo{title}{Program analysis and specialization for the {C}
  programming language}}.
\newblock \bibinfo{thesistype}{Ph.\,D. Dissertation}.
  \bibinfo{school}{University of Copenhagen (DIKU)}.
\newblock


\bibitem[Aref et~al\mbox{.}(2025)]%
        {aref2025rel}
\bibfield{author}{\bibinfo{person}{Molham Aref}, \bibinfo{person}{Paolo
  Guagliardo}, \bibinfo{person}{George Kastrinis}, \bibinfo{person}{Leonid
  Libkin}, \bibinfo{person}{Victor Marsault}, \bibinfo{person}{Wim Martens},
  \bibinfo{person}{Mary McGrath}, \bibinfo{person}{Filip Murlak},
  \bibinfo{person}{Nathaniel Nystrom}, \bibinfo{person}{Liat Peterfreund},
  {et~al\mbox{.}}} \bibinfo{year}{2025}\natexlab{}.
\newblock \showarticletitle{Rel: A programming language for relational data}.
  In \bibinfo{booktitle}{\emph{Companion of the 2025 International Conference
  on Management of Data}}. \bibinfo{pages}{283--296}.
\newblock


\bibitem[Aref et~al\mbox{.}(2015)]%
        {aref2015design}
\bibfield{author}{\bibinfo{person}{Molham Aref}, \bibinfo{person}{Balder
  Ten~Cate}, \bibinfo{person}{Todd~J Green}, \bibinfo{person}{Benny Kimelfeld},
  \bibinfo{person}{Dan Olteanu}, \bibinfo{person}{Emir Pasalic},
  \bibinfo{person}{Todd~L Veldhuizen}, {and} \bibinfo{person}{Geoffrey
  Washburn}.} \bibinfo{year}{2015}\natexlab{}.
\newblock \showarticletitle{Design and implementation of the {LogicBlox}
  system}. In \bibinfo{booktitle}{\emph{Proceedings of the 2015 ACM SIGMOD
  International Conference on Management of Data}}.
  \bibinfo{pages}{1371--1382}.
\newblock


\bibitem[Arntzenius and Krishnaswami(2020)]%
        {ArntzeniusK20}
\bibfield{author}{\bibinfo{person}{Michael Arntzenius} {and}
  \bibinfo{person}{Neel Krishnaswami}.} \bibinfo{year}{2020}\natexlab{}.
\newblock \showarticletitle{Semina{\"\i}ve Evaluation for a Higher-Order
  Functional Language}.
\newblock \bibinfo{journal}{\emph{Proceedings of the ACM on Programming
  Languages}} \bibinfo{volume}{4}, \bibinfo{number}{POPL}, Article
  \bibinfo{articleno}{22} (\bibinfo{year}{2020}).
\newblock
\urldef\tempurl%
\url{https://doi.org/10.1145/3371090}
\showDOI{\tempurl}


\bibitem[Balbin and Ramamohanarao(1987)]%
        {balbin1987generalization}
\bibfield{author}{\bibinfo{person}{Isaac Balbin} {and}
  \bibinfo{person}{Kotagiri Ramamohanarao}.} \bibinfo{year}{1987}\natexlab{}.
\newblock \showarticletitle{A generalization of the differential approach to
  recursive query evaluation}.
\newblock \bibinfo{journal}{\emph{The Journal of Logic Programming}}
  \bibinfo{volume}{4}, \bibinfo{number}{3} (\bibinfo{year}{1987}),
  \bibinfo{pages}{259--262}.
\newblock


\bibitem[Bamberg et~al\mbox{.}(2025)]%
        {BambergHG25}
\bibfield{author}{\bibinfo{person}{Bj{\"o}rn Bamberg}, \bibinfo{person}{Denis
  Hirn}, {and} \bibinfo{person}{Torsten Grust}.}
  \bibinfo{year}{2025}\natexlab{}.
\newblock \showarticletitle{How {DuckDB} is {USING KEY} to Unlock Recursive
  Query Performance}. In \bibinfo{booktitle}{\emph{Companion of the 2025
  International Conference on Management of Data}}. \bibinfo{pages}{31--34}.
\newblock
\urldef\tempurl%
\url{https://doi.org/10.1145/3722212.3725107}
\showDOI{\tempurl}


\bibitem[Bancilhon(1986)]%
        {bancilhon1985naive}
\bibfield{author}{\bibinfo{person}{Fran{\c{c}}ois Bancilhon}.}
  \bibinfo{year}{1986}\natexlab{}.
\newblock \showarticletitle{Naive evaluation of recursively defined relations}.
  In \bibinfo{booktitle}{\emph{On Knowledge Base Management Systems}}.
  \bibinfo{publisher}{Springer}, \bibinfo{pages}{165--178}.
\newblock


\bibitem[Bancilhon and Ramakrishnan(1986)]%
        {BancilhonR86}
\bibfield{author}{\bibinfo{person}{Fran{\c c}ois Bancilhon} {and}
  \bibinfo{person}{Raghu Ramakrishnan}.} \bibinfo{year}{1986}\natexlab{}.
\newblock \showarticletitle{An Amateur's Introduction to Recursive Query
  Processing Strategies}. In \bibinfo{booktitle}{\emph{Proceedings of the 1986
  ACM SIGMOD International Conference on Management of Data}}.
  \bibinfo{pages}{16--52}.
\newblock


\bibitem[Bravenboer and Smaragdakis(2009)]%
        {bravenboer2009strictly}
\bibfield{author}{\bibinfo{person}{Martin Bravenboer} {and}
  \bibinfo{person}{Yannis Smaragdakis}.} \bibinfo{year}{2009}\natexlab{}.
\newblock \showarticletitle{Strictly declarative specification of sophisticated
  points-to analyses}. In \bibinfo{booktitle}{\emph{Proceedings of the 24th ACM
  SIGPLAN Conference on Object-Oriented Programming, Systems, Languages, and
  Applications (OOPSLA)}}. \bibinfo{pages}{243--262}.
\newblock


\bibitem[Budiu et~al\mbox{.}(2023)]%
        {BudiuCMRT23}
\bibfield{author}{\bibinfo{person}{Mihai Budiu}, \bibinfo{person}{Tej Chajed},
  \bibinfo{person}{Frank McSherry}, \bibinfo{person}{Leonid Ryzhyk}, {and}
  \bibinfo{person}{Val Tannen}.} \bibinfo{year}{2023}\natexlab{}.
\newblock \showarticletitle{{DBSP}: Automatic Incremental View Maintenance for
  Rich Query Languages}.
\newblock \bibinfo{journal}{\emph{Proceedings of the VLDB Endowment}}
  \bibinfo{volume}{16}, \bibinfo{number}{7} (\bibinfo{year}{2023}),
  \bibinfo{pages}{1601--1614}.
\newblock


\bibitem[Ceri et~al\mbox{.}(1989)]%
        {ceri1989you}
\bibfield{author}{\bibinfo{person}{Stefano Ceri}, \bibinfo{person}{Georg
  Gottlob}, {and} \bibinfo{person}{Letizia Tanca}.}
  \bibinfo{year}{1989}\natexlab{}.
\newblock \showarticletitle{What you always wanted to know about {Datalog} (and
  never dared to ask)}.
\newblock \bibinfo{journal}{\emph{IEEE Transactions on Knowledge and Data
  Engineering}} \bibinfo{volume}{1}, \bibinfo{number}{1}
  (\bibinfo{year}{1989}), \bibinfo{pages}{146--166}.
\newblock


\bibitem[{DuckDB Foundation}(2026)]%
        {duckdbWith}
\bibfield{author}{\bibinfo{person}{{DuckDB Foundation}}.}
  \bibinfo{year}{2026}\natexlab{}.
\newblock \bibinfo{title}{{WITH} Clause}.
\newblock \bibinfo{howpublished}{DuckDB documentation,
  \url{https://duckdb.org/docs/current/sql/query_syntax/with}}.
\newblock
\newblock
\shownote{Accessed October 2026}.


\bibitem[Eisenberg and Melton(1999)]%
        {eisenberg1999sql}
\bibfield{author}{\bibinfo{person}{Andrew Eisenberg} {and} \bibinfo{person}{Jim
  Melton}.} \bibinfo{year}{1999}\natexlab{}.
\newblock \showarticletitle{{SQL}:1999, formerly known as {SQL3}}.
\newblock \bibinfo{journal}{\emph{ACM SIGMOD Record}} \bibinfo{volume}{28},
  \bibinfo{number}{1} (\bibinfo{year}{1999}), \bibinfo{pages}{131--138}.
\newblock


\bibitem[Fan et~al\mbox{.}(2019)]%
        {FanZZAKP19}
\bibfield{author}{\bibinfo{person}{Zhiwei Fan}, \bibinfo{person}{Jianqiao Zhu},
  \bibinfo{person}{Zuyu Zhang}, \bibinfo{person}{Aws Albarghouthi},
  \bibinfo{person}{Paraschos Koutris}, {and} \bibinfo{person}{Jignesh~M.
  Patel}.} \bibinfo{year}{2019}\natexlab{}.
\newblock \showarticletitle{Scaling-Up In-Memory {Datalog} Processing:
  Observations and Techniques}.
\newblock \bibinfo{journal}{\emph{Proceedings of the VLDB Endowment}}
  \bibinfo{volume}{12}, \bibinfo{number}{6} (\bibinfo{year}{2019}),
  \bibinfo{pages}{695--708}.
\newblock


\bibitem[Fischer et~al\mbox{.}(2024)]%
        {FischerHG24}
\bibfield{author}{\bibinfo{person}{Tim Fischer}, \bibinfo{person}{Denis Hirn},
  {and} \bibinfo{person}{Torsten Grust}.} \bibinfo{year}{2024}\natexlab{}.
\newblock \showarticletitle{{SQL} Engines Excel at the Execution of Imperative
  Programs}.
\newblock \bibinfo{journal}{\emph{Proceedings of the VLDB Endowment}}
  \bibinfo{volume}{17}, \bibinfo{number}{13} (\bibinfo{year}{2024}),
  \bibinfo{pages}{4696--4708}.
\newblock
\urldef\tempurl%
\url{https://doi.org/10.14778/3704965.3704976}
\showDOI{\tempurl}


\bibitem[Flores-Montoya and Schulte(2020)]%
        {ddisasm}
\bibfield{author}{\bibinfo{person}{Antonio Flores-Montoya} {and}
  \bibinfo{person}{Eric Schulte}.} \bibinfo{year}{2020}\natexlab{}.
\newblock \showarticletitle{Datalog Disassembly}. In
  \bibinfo{booktitle}{\emph{29th USENIX Security Symposium}}.
  \bibinfo{pages}{1075--1092}.
\newblock


\bibitem[Gaifman et~al\mbox{.}(1993)]%
        {gaifman1993undecidable}
\bibfield{author}{\bibinfo{person}{Haim Gaifman}, \bibinfo{person}{Harry~G.
  Mairson}, \bibinfo{person}{Yehoshua Sagiv}, {and} \bibinfo{person}{Moshe~Y.
  Vardi}.} \bibinfo{year}{1993}\natexlab{}.
\newblock \showarticletitle{Undecidable Optimization Problems for Database
  Logic Programs}.
\newblock \bibinfo{journal}{\emph{J. ACM}} \bibinfo{volume}{40},
  \bibinfo{number}{3} (\bibinfo{year}{1993}), \bibinfo{pages}{683--713}.
\newblock


\bibitem[Green et~al\mbox{.}(2013)]%
        {GreenHLZ13}
\bibfield{author}{\bibinfo{person}{Todd~J. Green}, \bibinfo{person}{Shan~Shan
  Huang}, \bibinfo{person}{Boon~Thau Loo}, {and} \bibinfo{person}{Wenchao
  Zhou}.} \bibinfo{year}{2013}\natexlab{}.
\newblock \showarticletitle{Datalog and Recursive Query Processing}.
\newblock \bibinfo{journal}{\emph{Foundations and Trends in Databases}}
  \bibinfo{volume}{5}, \bibinfo{number}{2} (\bibinfo{year}{2013}),
  \bibinfo{pages}{105--195}.
\newblock


\bibitem[Gu et~al\mbox{.}(2019)]%
        {gu2019rasql}
\bibfield{author}{\bibinfo{person}{Jiaqi Gu}, \bibinfo{person}{Yugo Watanabe},
  \bibinfo{person}{William Mazza}, \bibinfo{person}{Alexander Shkapsky},
  \bibinfo{person}{Mohan Yang}, \bibinfo{person}{Ling Ding}, {and}
  \bibinfo{person}{Carlo Zaniolo}.} \bibinfo{year}{2019}\natexlab{}.
\newblock \showarticletitle{{RaSQL}: Greater power and performance for big data
  analytics with recursive-aggregate-{SQL} on {Spark}}. In
  \bibinfo{booktitle}{\emph{Proceedings of the 2019 International Conference on
  Management of Data}}. \bibinfo{pages}{467--484}.
\newblock


\bibitem[Hajiyev et~al\mbox{.}(2006)]%
        {hajiyev2006codequest}
\bibfield{author}{\bibinfo{person}{Elnar Hajiyev}, \bibinfo{person}{Mathieu
  Verbaere}, {and} \bibinfo{person}{Oege de Moor}.}
  \bibinfo{year}{2006}\natexlab{}.
\newblock \showarticletitle{{codeQuest}: Scalable Source Code Queries with
  {Datalog}}. In \bibinfo{booktitle}{\emph{Proceedings of the 20th European
  Conference on Object-Oriented Programming (ECOOP)}}
  \emph{(\bibinfo{series}{Lecture Notes in Computer Science},
  Vol.~\bibinfo{volume}{4067})}. \bibinfo{publisher}{Springer},
  \bibinfo{pages}{2--27}.
\newblock
\urldef\tempurl%
\url{https://doi.org/10.1007/11785477_2}
\showDOI{\tempurl}


\bibitem[Herlihy et~al\mbox{.}(2025)]%
        {herlihy2025static}
\bibfield{author}{\bibinfo{person}{Anna Herlihy}, \bibinfo{person}{Anastasia
  Ailamaki}, {and} \bibinfo{person}{Martin Odersky}.}
  \bibinfo{year}{2025}\natexlab{}.
\newblock \showarticletitle{Static Typing Meets Adaptive Optimization: A
  Unified Approach to Recursive Queries}. In
  \bibinfo{booktitle}{\emph{Proceedings of the 19th International Symposium on
  Database Programming Languages}}. \bibinfo{pages}{1--6}.
\newblock
\urldef\tempurl%
\url{https://doi.org/10.1145/3735106.3736533}
\showDOI{\tempurl}


\bibitem[Herlihy et~al\mbox{.}(2026)]%
        {herlihy2026lir}
\bibfield{author}{\bibinfo{person}{Anna Herlihy}, \bibinfo{person}{Amir
  Shaikhha}, \bibinfo{person}{Anastasia Ailamaki}, {and}
  \bibinfo{person}{Martin Odersky}.} \bibinfo{year}{2026}\natexlab{}.
\newblock \showarticletitle{Language-Integrated Recursive Queries}. In
  \bibinfo{booktitle}{\emph{European Conference on Object-Oriented Programming
  (ECOOP)}} \emph{(\bibinfo{series}{LIPIcs}, Vol.~\bibinfo{volume}{372})}.
  \bibinfo{pages}{12:1--12:30}.
\newblock
\urldef\tempurl%
\url{https://doi.org/10.4230/LIPIcs.ECOOP.2026.12}
\showDOI{\tempurl}


\bibitem[Hirn and Grust(2021)]%
        {HirnG21}
\bibfield{author}{\bibinfo{person}{Denis Hirn} {and} \bibinfo{person}{Torsten
  Grust}.} \bibinfo{year}{2021}\natexlab{}.
\newblock \showarticletitle{One {WITH RECURSIVE} is Worth Many {GOTO}s}. In
  \bibinfo{booktitle}{\emph{Proceedings of the 2021 International Conference on
  Management of Data}}. \bibinfo{pages}{723--735}.
\newblock


\bibitem[Hirn and Grust(2023)]%
        {hirn2023fix}
\bibfield{author}{\bibinfo{person}{Denis Hirn} {and} \bibinfo{person}{Torsten
  Grust}.} \bibinfo{year}{2023}\natexlab{}.
\newblock \showarticletitle{A Fix for the Fixation on Fixpoints}. In
  \bibinfo{booktitle}{\emph{Proceedings of the 13th Conference on Innovative
  Data Systems Research (CIDR)}}.
\newblock


\bibitem[{International Organization for Standardization}(1999)]%
        {sql1999}
\bibfield{author}{\bibinfo{person}{{International Organization for
  Standardization}}.} \bibinfo{year}{1999}\natexlab{}.
\newblock \bibinfo{title}{{ISO/IEC 9075-2:1999}, Information technology ---
  Database languages --- {SQL} --- Part 2: Foundation (\mbox{SQL/Foundation})}.
\newblock
\newblock


\bibitem[Jordan et~al\mbox{.}(2016)]%
        {souffle}
\bibfield{author}{\bibinfo{person}{Herbert Jordan}, \bibinfo{person}{Bernhard
  Scholz}, {and} \bibinfo{person}{Pavle Suboti{\'c}}.}
  \bibinfo{year}{2016}\natexlab{}.
\newblock \showarticletitle{Souffl{\'e}: On synthesis of program analyzers}. In
  \bibinfo{booktitle}{\emph{International Conference on Computer Aided
  Verification}}. Springer, \bibinfo{pages}{422--430}.
\newblock


\bibitem[Lambrecht et~al\mbox{.}(2025)]%
        {LambrechtGBN25}
\bibfield{author}{\bibinfo{person}{Louisa Lambrecht}, \bibinfo{person}{Torsten
  Grust}, \bibinfo{person}{Altan Birler}, {and} \bibinfo{person}{Thomas
  Neumann}.} \bibinfo{year}{2025}\natexlab{}.
\newblock \showarticletitle{Trampoline-Style Queries for {SQL}}. In
  \bibinfo{booktitle}{\emph{Proceedings of the 15th Annual Conference on
  Innovative Data Systems Research (CIDR)}}.
\newblock


\bibitem[Madsen et~al\mbox{.}(2016)]%
        {flix}
\bibfield{author}{\bibinfo{person}{Magnus Madsen}, \bibinfo{person}{Ming-Ho
  Yee}, {and} \bibinfo{person}{Ond{\v{r}}ej Lhot{\'a}k}.}
  \bibinfo{year}{2016}\natexlab{}.
\newblock \showarticletitle{From {Datalog} to {Flix}: A declarative language
  for fixed points on lattices}.
\newblock \bibinfo{journal}{\emph{ACM SIGPLAN Notices}} \bibinfo{volume}{51},
  \bibinfo{number}{6} (\bibinfo{year}{2016}), \bibinfo{pages}{194--208}.
\newblock


\bibitem[{Materialize, Inc.}(2023)]%
        {MaterializeWMR}
\bibfield{author}{\bibinfo{person}{{Materialize, Inc.}}}
  \bibinfo{year}{2023}\natexlab{}.
\newblock \bibinfo{title}{Recursive {CTE}s ({WITH MUTUALLY RECURSIVE}) in
  {Materialize}}.
\newblock
  \bibinfo{howpublished}{\url{https://materialize.com/docs/sql/recursive-ctes/}}.
\newblock


\bibitem[Neumann and Freitag(2020)]%
        {neumann2020umbra}
\bibfield{author}{\bibinfo{person}{Thomas Neumann} {and}
  \bibinfo{person}{Michael Freitag}.} \bibinfo{year}{2020}\natexlab{}.
\newblock \showarticletitle{Umbra: A Disk-Based System with In-Memory
  Performance}. In \bibinfo{booktitle}{\emph{Proceedings of the 10th Annual
  Conference on Innovative Data Systems Research (CIDR)}}.
\newblock


\bibitem[Ordonez(2005)]%
        {ordonez2005optimizing}
\bibfield{author}{\bibinfo{person}{Carlos Ordonez}.}
  \bibinfo{year}{2005}\natexlab{}.
\newblock \showarticletitle{Optimizing Recursive Queries in {SQL}}. In
  \bibinfo{booktitle}{\emph{Proceedings of the 2005 ACM SIGMOD International
  Conference on Management of Data}}. \bibinfo{pages}{834--839}.
\newblock


\bibitem[Ordonez(2010)]%
        {ordonez2010optimization}
\bibfield{author}{\bibinfo{person}{Carlos Ordonez}.}
  \bibinfo{year}{2010}\natexlab{}.
\newblock \showarticletitle{Optimization of Linear Recursive Queries in {SQL}}.
\newblock \bibinfo{journal}{\emph{IEEE Transactions on Knowledge and Data
  Engineering}} \bibinfo{volume}{22}, \bibinfo{number}{2}
  (\bibinfo{year}{2010}), \bibinfo{pages}{264--277}.
\newblock


\bibitem[Raasveldt and M{\"u}hleisen(2019)]%
        {duckdb}
\bibfield{author}{\bibinfo{person}{Mark Raasveldt} {and}
  \bibinfo{person}{Hannes M{\"u}hleisen}.} \bibinfo{year}{2019}\natexlab{}.
\newblock \showarticletitle{{DuckDB}: an embeddable analytical database}. In
  \bibinfo{booktitle}{\emph{Proceedings of the 2019 International Conference on
  Management of Data}}. \bibinfo{pages}{1981--1984}.
\newblock


\bibitem[Ramakrishnan et~al\mbox{.}(1989)]%
        {ramakrishnan1989proof}
\bibfield{author}{\bibinfo{person}{Raghu Ramakrishnan},
  \bibinfo{person}{Yehoshua Sagiv}, \bibinfo{person}{Jeffrey~D. Ullman}, {and}
  \bibinfo{person}{Moshe~Y. Vardi}.} \bibinfo{year}{1989}\natexlab{}.
\newblock \showarticletitle{Proof-Tree Transformation Theorems and Their
  Applications}. In \bibinfo{booktitle}{\emph{Proceedings of the Eighth ACM
  SIGACT-SIGMOD-SIGART Symposium on Principles of Database Systems}}.
  \bibinfo{pages}{172--181}.
\newblock


\bibitem[Reps(1998)]%
        {reps1998program}
\bibfield{author}{\bibinfo{person}{Thomas Reps}.}
  \bibinfo{year}{1998}\natexlab{}.
\newblock \showarticletitle{Program analysis via graph reachability}.
\newblock \bibinfo{journal}{\emph{Information and Software Technology}}
  \bibinfo{volume}{40}, \bibinfo{number}{11--12} (\bibinfo{year}{1998}),
  \bibinfo{pages}{701--726}.
\newblock


\bibitem[Sahebolamri et~al\mbox{.}(2023)]%
        {SahebolamriBMM23}
\bibfield{author}{\bibinfo{person}{Arash Sahebolamri},
  \bibinfo{person}{Langston Barrett}, \bibinfo{person}{Scott Moore}, {and}
  \bibinfo{person}{Kristopher Micinski}.} \bibinfo{year}{2023}\natexlab{}.
\newblock \showarticletitle{Bring Your Own Data Structures to {Datalog}}.
\newblock \bibinfo{journal}{\emph{Proceedings of the ACM on Programming
  Languages}} \bibinfo{volume}{7}, \bibinfo{number}{OOPSLA2}
  (\bibinfo{year}{2023}).
\newblock


\bibitem[Sahebolamri et~al\mbox{.}(2022)]%
        {SahebolamriGM22}
\bibfield{author}{\bibinfo{person}{Arash Sahebolamri}, \bibinfo{person}{Thomas
  Gilray}, {and} \bibinfo{person}{Kristopher Micinski}.}
  \bibinfo{year}{2022}\natexlab{}.
\newblock \showarticletitle{Seamless Deductive Inference via Macros}. In
  \bibinfo{booktitle}{\emph{Proceedings of the 31st ACM SIGPLAN International
  Conference on Compiler Construction (CC)}}. \bibinfo{pages}{77--88}.
\newblock
\urldef\tempurl%
\url{https://doi.org/10.1145/3497776.3517779}
\showDOI{\tempurl}


\bibitem[Shahrokhi et~al\mbox{.}(2024)]%
        {shahrokhi2024pytond}
\bibfield{author}{\bibinfo{person}{Hesam Shahrokhi}, \bibinfo{person}{Amirali
  Kaboli}, \bibinfo{person}{Mahdi Ghorbani}, {and} \bibinfo{person}{Amir
  Shaikhha}.} \bibinfo{year}{2024}\natexlab{}.
\newblock \showarticletitle{Pytond: Efficient Python data science on the
  shoulders of databases}. In \bibinfo{booktitle}{\emph{2024 IEEE 40th
  International Conference on Data Engineering (ICDE)}}. IEEE,
  \bibinfo{pages}{423--435}.
\newblock


\bibitem[Shaikhha(2025)]%
        {shaikhha2025hojabr}
\bibfield{author}{\bibinfo{person}{Amir Shaikhha}.}
  \bibinfo{year}{2025}\natexlab{}.
\newblock \showarticletitle{Hojabr: Towards a Theory of Everything for AI and
  Data Analytics}.
\newblock \bibinfo{journal}{\emph{arXiv preprint arXiv:2512.23925}}
  (\bibinfo{year}{2025}).
\newblock


\bibitem[Shaikhha et~al\mbox{.}(2026a)]%
        {dl2sql}
\bibfield{author}{\bibinfo{person}{Amir Shaikhha}, \bibinfo{person}{Anna
  Herlihy}, {and} \bibinfo{person}{Hung Ngo}.}
  \bibinfo{year}{2026}\natexlab{a}.
\newblock \showarticletitle{Compiling Linear {Datalog} to {SQL} for Program
  Analysis}.
\newblock \bibinfo{journal}{\emph{arXiv preprint arXiv:2609.06301}}
  (\bibinfo{year}{2026}).
\newblock


\bibitem[Shaikhha et~al\mbox{.}(2024)]%
        {DBLP:journals/pacmmod/ShaikhhaSSN24}
\bibfield{author}{\bibinfo{person}{Amir Shaikhha}, \bibinfo{person}{Dan Suciu},
  \bibinfo{person}{Maximilian Schleich}, {and} \bibinfo{person}{Hung~Q. Ngo}.}
  \bibinfo{year}{2024}\natexlab{}.
\newblock \showarticletitle{Optimizing Nested Recursive Queries}.
\newblock \bibinfo{journal}{\emph{Proc. {ACM} Manag. Data}}
  \bibinfo{volume}{2}, \bibinfo{number}{1} (\bibinfo{year}{2024}),
  \bibinfo{pages}{16:1--16:27}.
\newblock
\urldef\tempurl%
\url{https://doi.org/10.1145/3639271}
\showDOI{\tempurl}


\bibitem[Shaikhha et~al\mbox{.}(2026b)]%
        {raqlet}
\bibfield{author}{\bibinfo{person}{Amir Shaikhha}, \bibinfo{person}{Youning
  Xia}, \bibinfo{person}{Meisam Tarabkhah}, \bibinfo{person}{Jazal Saleem},
  {and} \bibinfo{person}{Anna Herlihy}.} \bibinfo{year}{2026}\natexlab{b}.
\newblock \showarticletitle{{Raqlet}: Cross-Paradigm Compilation for Recursive
  Queries}. In \bibinfo{booktitle}{\emph{Proceedings of the 16th Annual
  Conference on Innovative Data Systems Research (CIDR)}}.
  \bibinfo{address}{Chaminade, USA}.
\newblock


\bibitem[Shalygina and Novikov(2017)]%
        {shalygina2017}
\bibfield{author}{\bibinfo{person}{Galina Shalygina} {and}
  \bibinfo{person}{Boris Novikov}.} \bibinfo{year}{2017}\natexlab{}.
\newblock \showarticletitle{Implementing Common Table Expressions for
  {MariaDB}}. In \bibinfo{booktitle}{\emph{Proceedings of the Second Conference
  on Software Engineering and Information Management (SEIM)}}
  \emph{(\bibinfo{series}{CEUR Workshop Proceedings},
  Vol.~\bibinfo{volume}{1864})}.
\newblock


\bibitem[Shkapsky et~al\mbox{.}(2016)]%
        {shkapsky2016big}
\bibfield{author}{\bibinfo{person}{Alexander Shkapsky}, \bibinfo{person}{Mohan
  Yang}, \bibinfo{person}{Matteo Interlandi}, \bibinfo{person}{Hsuan Chiu},
  \bibinfo{person}{Tyson Condie}, {and} \bibinfo{person}{Carlo Zaniolo}.}
  \bibinfo{year}{2016}\natexlab{}.
\newblock \showarticletitle{Big data analytics with {Datalog} queries on
  {Spark}}. In \bibinfo{booktitle}{\emph{Proceedings of the 2016 International
  Conference on Management of Data}}. \bibinfo{pages}{1135--1149}.
\newblock


\bibitem[Skvortsov et~al\mbox{.}(2024)]%
        {SkvortsovXBL24}
\bibfield{author}{\bibinfo{person}{Evgeny Skvortsov}, \bibinfo{person}{Yilin
  Xia}, \bibinfo{person}{Shawn Bowers}, {and} \bibinfo{person}{Bertram
  Lud{\"a}scher}.} \bibinfo{year}{2024}\natexlab{}.
\newblock \showarticletitle{The {Logica} System: Elevating {SQL} Databases to
  Declarative Data Science Engines}. In \bibinfo{booktitle}{\emph{Datalog 2.0,
  CEUR Workshop Proceedings Vol. 3801}}. \bibinfo{pages}{69--73}.
\newblock


\bibitem[Sun et~al\mbox{.}(2025)]%
        {SunSGMK25}
\bibfield{author}{\bibinfo{person}{Yihao Sun}, \bibinfo{person}{Ahmedur~Rahman
  Shovon}, \bibinfo{person}{Thomas Gilray}, \bibinfo{person}{Kristopher
  Micinski}, {and} \bibinfo{person}{Sidharth Kumar}.}
  \bibinfo{year}{2025}\natexlab{}.
\newblock \showarticletitle{Optimizing {Datalog} for the {GPU}}. In
  \bibinfo{booktitle}{\emph{Proceedings of the 30th ACM International
  Conference on Architectural Support for Programming Languages and Operating
  Systems (ASPLOS)}}.
\newblock


\bibitem[Tamaki and Sato(1984)]%
        {tamaki1984unfold}
\bibfield{author}{\bibinfo{person}{Hisao Tamaki} {and} \bibinfo{person}{Taisuke
  Sato}.} \bibinfo{year}{1984}\natexlab{}.
\newblock \showarticletitle{Unfold/Fold Transformation of Logic Programs}. In
  \bibinfo{booktitle}{\emph{Proceedings of the Second International Logic
  Programming Conference}}. \bibinfo{pages}{127--138}.
\newblock


\bibitem[Tarjan(1972)]%
        {tarjan1972depth}
\bibfield{author}{\bibinfo{person}{Robert Tarjan}.}
  \bibinfo{year}{1972}\natexlab{}.
\newblock \showarticletitle{Depth-first search and linear graph algorithms}.
\newblock \bibinfo{journal}{\emph{SIAM J. Comput.}} \bibinfo{volume}{1},
  \bibinfo{number}{2} (\bibinfo{year}{1972}), \bibinfo{pages}{146--160}.
\newblock


\bibitem[Terracina et~al\mbox{.}(2008)]%
        {terracina2008}
\bibfield{author}{\bibinfo{person}{Giorgio Terracina}, \bibinfo{person}{Nicola
  Leone}, \bibinfo{person}{Vincenzino Lio}, {and} \bibinfo{person}{Claudio
  Panetta}.} \bibinfo{year}{2008}\natexlab{}.
\newblock \showarticletitle{Experimenting with Recursive Queries in Database
  and Logic Programming Systems}.
\newblock \bibinfo{journal}{\emph{Theory and Practice of Logic Programming}}
  \bibinfo{volume}{8}, \bibinfo{number}{2} (\bibinfo{year}{2008}),
  \bibinfo{pages}{129--165}.
\newblock


\bibitem[Wang et~al\mbox{.}(2017)]%
        {graspan}
\bibfield{author}{\bibinfo{person}{Kai Wang}, \bibinfo{person}{Aftab Hussain},
  \bibinfo{person}{Zhiqiang Zuo}, \bibinfo{person}{Guoqing Xu}, {and}
  \bibinfo{person}{Ardalan Amiri~Sani}.} \bibinfo{year}{2017}\natexlab{}.
\newblock \showarticletitle{Graspan: A Single-machine Disk-based Graph System
  for Interprocedural Static Analyses of Large-scale Systems Code}. In
  \bibinfo{booktitle}{\emph{Proceedings of the Twenty-Second International
  Conference on Architectural Support for Programming Languages and Operating
  Systems (ASPLOS)}}. \bibinfo{pages}{389--404}.
\newblock
\urldef\tempurl%
\url{https://doi.org/10.1145/3037697.3037744}
\showDOI{\tempurl}


\bibitem[Zhang et~al\mbox{.}(1990)]%
        {zhang1990linearize}
\bibfield{author}{\bibinfo{person}{Weining Zhang}, \bibinfo{person}{Clement~T.
  Yu}, {and} \bibinfo{person}{Daniel Troy}.} \bibinfo{year}{1990}\natexlab{}.
\newblock \showarticletitle{Necessary and sufficient conditions to linearize
  doubly recursive programs in logic databases}.
\newblock \bibinfo{journal}{\emph{ACM Transactions on Database Systems}}
  \bibinfo{volume}{15}, \bibinfo{number}{3} (\bibinfo{year}{1990}),
  \bibinfo{pages}{459--482}.
\newblock


\bibitem[Zhao et~al\mbox{.}(2025)]%
        {flowlog}
\bibfield{author}{\bibinfo{person}{Hangdong Zhao}, \bibinfo{person}{Zhenghong
  Yu}, \bibinfo{person}{Srinag Rao}, \bibinfo{person}{Simon Frisk},
  \bibinfo{person}{Zhiwei Fan}, {and} \bibinfo{person}{Paraschos Koutris}.}
  \bibinfo{year}{2025}\natexlab{}.
\newblock \showarticletitle{{FlowLog}: Efficient and Extensible {Datalog} via
  Incrementality}.
\newblock \bibinfo{journal}{\emph{Proceedings of the VLDB Endowment}}
  \bibinfo{volume}{19}, \bibinfo{number}{3} (\bibinfo{year}{2025}),
  \bibinfo{pages}{361--374}.
\newblock
\urldef\tempurl%
\url{https://doi.org/10.14778/3778092.3778098}
\showDOI{\tempurl}


\end{thebibliography}

\end{document}